\documentclass[aps,prl,floatfix,reprint,twocolumn,amsmath,amssymb,nofootinbib]{revtex4-2}
\usepackage[T1]{fontenc}
\usepackage[utf8]{inputenc}
\usepackage{lmodern,microtype}
\usepackage{graphicx,xcolor}
\usepackage{pgfplots}
\usepackage[hidelinks]{hyperref}
\pgfplotsset{compat=1.17}
\definecolor{pcTeal}{HTML}{00786E}
\definecolor{pcPurple}{HTML}{755485}
\definecolor{pcAmber}{HTML}{B36B2D}
\definecolor{pcSlate}{HTML}{586875}
\pgfplotsset{capacity/.style={
  axis lines=box,axis line style={black,line width=0.5pt},
  tick pos=both,tick align=inside,major tick length=2.4pt,
  xticklabel pos=lower,yticklabel pos=left,
  tick label style={font=\footnotesize,/pgf/number format/fixed,/pgf/number format/precision=2},label style={font=\footnotesize},
  title style={font=\footnotesize},legend style={draw=none,fill=none,font=\scriptsize,
  row sep=-1.0pt,inner sep=2pt},legend cell align=left,
  grid=none,xmin=0,enlarge x limits=false}}
\newcommand{\lead}[1]{\par\addvspace{3.5pt}\noindent\textit{#1.}\enspace}
\begin{document}
%\title{Phase-covariant qubit channels: \\ Two-way quantum capacity bounds and ultimate limits for quantum memories}
% \title{Phase-covariant qubit channels: Two-way quantum capacity bounds \\ and ultimate input-output perfomance of quantum memories}
% \title{Phase-covariant qubit channels: Two-way quantum capacity bounds \\ and fundamental limits of quantum memories}
% \title{Two-way quantum capacity bounds for phase-covariant qubit channels\\ and fundamental limits of quantum memories}
\title{Two-Way Quantum Capacity Bounds \\ for Phase-Covariant
Qubit Channels and Quantum Memories}
\author{Stefano Pirandola}
\affiliation{Department of Computer Science, University of York, York YO10 5GH, United Kingdom}
\begin{abstract}
We derive upper bounds on qubit communication jointly affected by energy relaxation and dephasing, allowing arbitrary adaptive protocols and unlimited two-way classical assistance. Exploiting the symmetry of the noise, we connect the entanglement gained
in a channel use to that retained by a two-qubit probe,
improving on prior capacity bounds, including for
channels with thermal excitation. We then apply these
results to quantum memories. For exponential storage
models, relaxation and coherence times yield fundamental
upper limits on write-readout efficiency: the logical
qubits reliably recovered per physical qubit stored. Examples using reported parameters of superconducting
and mechanical memories provide fundamental benchmarks
for reliable quantum storage.
\end{abstract}
\maketitle

Phase-covariant qubit channels describe relaxation and
dephasing, including thermal excitation. Their two-way assisted quantum capacity, $Q_2$, is the
highest rate of reliable quantum communication achievable
with unlimited two-way classical communication~\cite{b3}. Bounding
this rate requires controlling adaptive protocols,
whose inputs may depend on earlier outcomes and
entanglement established in previous rounds.

% Here derive a tighter upper bound on $Q_2$ of the phase covariant channel. At a fixed input excitation, we show that the largest gain in
% regularized relative entropy of entanglement equals this
% measure evaluated on the output of a two-qubit probe.
% Combining this reduction with the amplitude-damping
% result of Ref.~\cite{b1}, we bound simultaneous damping
% and dephasing through a channel mixture whose branches
% share the same input population. The resulting converse
% improves on earlier bounds~\cite{b4,b5} and, in certified
% regimes, every level of the product-comparator hierarchy
% of Ref.~\cite{b7}. Our improved capacity bound is also extended to include thermal excitation.

Here we derive tighter upper bounds on $Q_2$ for
phase-covariant qubit channels. At a fixed input
excited-state population, we show that the largest gain
in regularized relative entropy of entanglement equals
the same measure evaluated on the output of a two-qubit
probe. Combining this reduction with the amplitude-damping
result of Ref.~\cite{b1}, we obtain a bound for simultaneous
damping and dephasing by expressing the channel as a mixture
whose branches share the same input population. The resulting
converse improves on earlier bounds~\cite{b4,b5} and,
in certified regimes, on every level of the product-comparator
hierarchy of Ref.~\cite{b7}. We also apply the reduction
to channels with thermal excitation, obtaining improved
bounds when both excitation and relaxation are present.

These results establish fundamental upper limits on
quantum-memory write-readout efficiency: the logical
qubits reliably recovered per physical storage use.
For independent exponential storage noise, relaxation
and coherence times determine ceilings on this
efficiency and the associated logical output throughput.
Evaluations using reported parameters of superconducting
and mechanical
memories~\cite{Reagor2016,Milul2023,Ganjam2024,Bozkurt2025}
provide benchmarks valid even with ideal encoding and
recovery. Proofs and numerical methods are presented
in Appendices~\ref{app:tools}--\ref{app:numerics}.

\lead{The channel}
Phase covariance means that applying an energy-basis phase rotation before storage produces the same rotation after readout. In the energy basis $\{|0\rangle,|1\rangle\}$, a phase rotation by
angle $\phi$ is represented by the unitary $U_\phi = |0\rangle\langle 0| + e^{i\phi}|1\rangle\langle 1|$. A qubit channel $\mathcal N$ is phase covariant if, for every input
state $\rho$ and every $\phi\in[0,2\pi)$,
\begin{equation}
    \mathcal N\!\left(U_\phi \rho U_\phi^\dagger\right)
  = U_\phi\,\mathcal N(\rho)\,U_\phi^\dagger.
\end{equation}
Thus, rotating the qubit before storage has the same effect as
applying the same rotation after readout.

In the energy basis, a phase-covariant qubit
channel $\mathcal N$ is specified by its excitation probability $u$,
decay probability $d$, and coherence multiplier $\lambda\in\mathbb C$,
defined by
\begin{align}
  &u := \langle 1|\mathcal N(|0\rangle\langle 0|)|1\rangle,\\
  &d := \langle 0|\mathcal N(|1\rangle\langle 1|)|0\rangle,\\
  &\mathcal N(|0\rangle\langle 1|) = \lambda\,|0\rangle\langle 1|.
\end{align}
Thus, if $x:=\rho_{11}$ is the input excited-state population and
$z:=\rho_{01}$ is the input coherence (so that $\rho_{00}=1-x$ and $\rho_{10}=z^{*}$), their output values are
\begin{equation}
  x'=u(1-x)+(1-d)x,~~ z'=\lambda z.
  \label{eq:channel}
\end{equation}
The physical parameter range is $0\le u,d\le 1$ and
$|\lambda|^2\le (1-u)(1-d)$. 
% We write $c:=|\lambda|$ for the
% fraction of coherence retained after storage. Since the receiver
% can remove the phase of $\lambda$ by a rotation about $Z$, the
% two-way quantum capacity depends only on $(u,d,c)$.
Writing $\lambda=c e^{i\theta}$, we define
$c=|\lambda|$ as the fraction of the input coherence magnitude
retained after storage. The receiver can cancel the phase
$e^{i\theta}$ by applying a $Z$-rotation $U_\theta$ after readout. This local
unitary leaves $Q_2$ unchanged, so  the
two-way quantum capacity depends only on $(u,d,c)$ and we can use $z\mapsto cz$ below. Preparing $|0\rangle$ measures the probability $u$ of gaining an excitation; preparing $|1\rangle$ measures the probability $d$ of losing one. Preparing $|+\rangle=(|0\rangle+|1\rangle)/\sqrt{2}$ measures $c$ through the surviving Ramsey contrast. These three quantities determine the channel. If $c^2\le ud$, the channel breaks entanglement with every reference and $Q_2=0$.

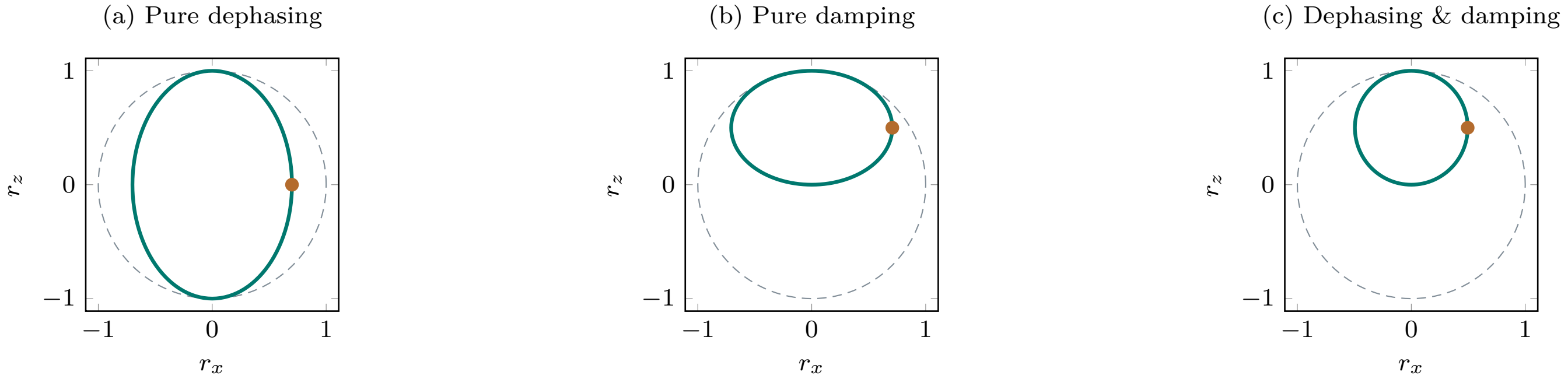
\begin{figure*}[t]
\centering
\def\blochpanel#1#2#3#4{%
\begin{tikzpicture}
\begin{axis}[capacity,width=0.322\textwidth,height=4.45cm,
 axis equal image,xmin=-1.11,xmax=1.11,ymin=-1.11,ymax=1.11,
 xlabel={$r_x$},ylabel={$r_z$},xtick={-1,0,1},ytick={-1,0,1},
 title={#1},clip=true]
 \addplot[pcSlate!75,densely dashed,thin,domain=0:360,samples=121,variable=\t]
   ({cos(\t)},{sin(\t)});
 \addplot[pcTeal,very thick,domain=0:360,samples=121,variable=\t]
   ({#2*cos(\t)},{#3+#4*sin(\t)});
 \addplot[pcAmber,only marks,mark=*,mark size=2pt] coordinates {(#2,#3)};
\end{axis}
\end{tikzpicture}}
\blochpanel{(a) Pure dephasing}{0.7}{0}{1}\hfill%
\blochpanel{(b) Pure damping}{0.70710678}{0.5}{0.5}\hfill%
\blochpanel{(c) Dephasing \& damping}{0.49497475}{0.5}{0.5}
\vspace{-0.2cm}
\caption{How the two processes of dephasing and damping act on a qubit. In a meridian of the Bloch sphere, $r_x=2\operatorname{Re}z$ and $r_z=1-2x$. The dashed unit circle is the set of pure input states in this plane; the solid ellipse is its image. The dot is the output for $|+\rangle$. (a) A phase flip with probability $p=0.15$ reduces the equatorial radius and preserves the poles (action of channel $\mathcal{D}_p$). (b) Decay with probability $g=0.5$ moves the center toward the ground state at the north pole (action of channel $\mathcal{A}_g$). (c) Their composition gives the same population shift as in (b), with a smaller equatorial radius (action of composite channel $\mathcal{F}_{g,p}$).}
\label{fig:noise}
\end{figure*}

Within the family of phase-covariant channels, we can identify a subfamily
which preserves the ground state, specified by $u=0$. Up to an output $Z$-rotation, every channel in this subfamily can be written as
\begin{equation}
  \mathcal F_{g,p}=\mathcal D_p\circ\mathcal A_g,
\end{equation}
where $\mathcal A_g$ is the amplitude-damping channel with decay
probability $g$, and $\mathcal D_p(\rho)=(1-p)\rho+pZ\rho Z$ is the
dephasing channel with phase-flip probability $p$. The correspondence
with the general channel parameters is
\begin{equation}
  u=0,~~ d=g,~~ c=(1-2p)\sqrt{1-g},
  \label{eq:ground-state-subfamily}
\end{equation}
with $0\leq g\leq1$ and $0\leq p\leq1/2$.
This dephasing-damping channel $\mathcal{F}_{g,p}$ can describe the decoherence process within a quantum memory, as we discuss in detail afterwards.

Figure~\ref{fig:noise} shows how population and phase noise act on the Bloch sphere. Zero-temperature amplitude damping $\mathcal A_g$ sends $|1\rangle$ to $|0\rangle$ with probability $g$ and leaves $|0\rangle$ unchanged. Its excited population is multiplied by $1-g$, whereas its coherence is multiplied by $\sqrt{1-g}$. 
%This square root is the amplitude for the bath to remain in its initial state, the branch that can interfere with a qubit initially in the ground state. 
Pure dephasing $\mathcal D_p$ applies $Z$ with probability $p$ and leaves both populations unchanged. Averaging over the two possible phase signs multiplies the coherence by $1-2p$. The damping and dephasing processes commute, so we have $\mathcal F_{g,p}:=\mathcal A_g \circ \mathcal D_p = \mathcal D_p \circ \mathcal A_g$. 

\begin{figure}[tb]
\centering
\includegraphics[width=1\linewidth]{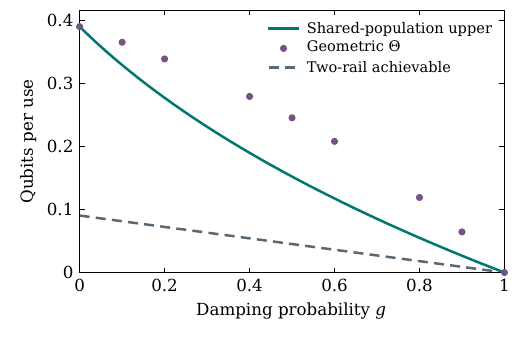}
\vspace{-0.5cm}
\caption{Bounds for $Q_2$ of the dephasing-damping channel $\mathcal{F}_{g,p}$, for various damping probabilities $g$ at fixed dephasing value of $p=0.15$. The solid curve is the shared-population upper bound of Eq.~\eqref{eq:shared}. Circles give the single-copy geometric R\'enyi $\Theta$ converse at $\alpha=1+2^{-20}$~\cite{b4,b5}. The dashed line is the lower bound given by the two-rail rate: the receiver detects a surviving excitation, leaving only a logical phase error~\cite{b4}.}\label{fig:0}
\end{figure}

\begin{figure}[tb]
\centering
\includegraphics[width=1\linewidth]{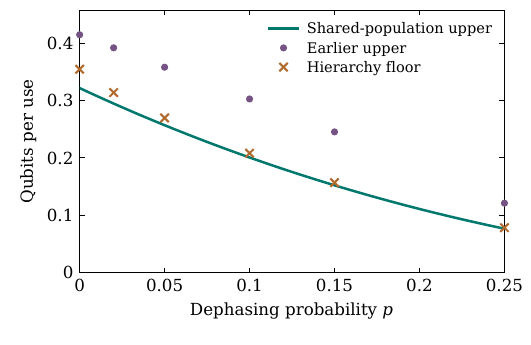}
\vspace{-0.5cm}
\caption{Bounds for $Q_2$ of the dephasing-damping channel $\mathcal{F}_{g,p}$, for various dephasing probabilities $p$ at fixed damping value of $g=0.5$. The solid curve gives Eq.~\eqref{eq:shared} and circles give the previous upper envelope (See Appendix~\ref{app:numerics} for details). Each cross is a certified floor on the \emph{value of the product-comparator bound} of Ref.~\cite{b7}. Where a cross lies above the solid curve, every level of that hierarchy gives a weaker ceiling on $Q_2$.}\label{fig:1}
\end{figure}

\lead{Entanglement gained in one use}
For an input excited with probability $x$, prepare the two-qubit state $|\phi_x\rangle=\sqrt{1-x}|00\rangle+\sqrt{x}|11\rangle$ and pass the second qubit through $\mathcal N$. Call the resulting state 
\begin{equation}
 \omega_x= (\mathrm{id}_R \otimes \mathcal{N})(\phi_{x}),~\phi_{x}=|\phi_x\rangle \langle\phi_x|.   
\end{equation}
Let $E_R$ be the relative entropy of entanglement (distance to the set of separable states), and $E_R^\infty$ its asymptotic value per copy~\cite{b12}. Our general result is that, for a phase-covariant channel $\mathcal{N}=\mathcal{N}_{u,d,c}$, we may write
\begin{equation}
 Q_2(\mathcal N)\le \sup_{0\le x\le1} E_R^\infty(\omega_x)
             \le \sup_{0\le x\le1} E_R(\omega_x).
 \label{eq:general}
\end{equation}
In fact, $E_R^\infty(\omega_x)$ is exactly the largest \emph{increase} of this entanglement measure in one channel use at population $x$, allowing arbitrary prior correlations. The unregularized right-hand side is computable: at fixed $x$ the test is a two-qubit state, for which positivity under partial transpose characterizes separability. 
%Equality for the gain fixes how much regularized entanglement a use can add. Recovering that amount as Bell pairs is a separate distillation problem. 
For a channel that treats $|0\rangle$ and $|1\rangle$ differently, optimizing $x$ is essential.

Why can a two-qubit probe bound an adaptive protocol? Consider many independent copies of the state just before one use, including the parties' memories. Their input qubits can be grouped by total excitation. Within each group the phase and permutation symmetry permits an exact simulation using a shared entangled resource~\cite{b1}. Measuring total excitation on the \emph{reference} halves of copies of $\omega_x$ produces exactly the required resources with exactly the required probabilities. The cost of ignoring coherence between the groups grows only logarithmically with the number of copies. After division by that number, the cost disappears. Summing the gain over the successive uses gives Eq.~\eqref{eq:general}; the memory systems carry the entire measurement record through this argument. See Appendix~\ref{app:tools} for preliminary tools and Appendix~\ref{app:sector} for a detailed proof.

\begin{figure}[t]
\centering
    \includegraphics[width=1\linewidth]{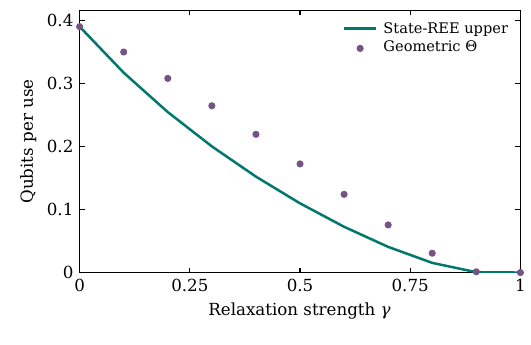}
    \vspace{-0.5cm}
\caption{Bounds for $Q_2$ of the generalized dephasing-damping channel $\mathcal F_{\gamma,p,N}$ versus relaxation strength $\gamma$, for fixed dephasing probability $p=0.15$ and bath excited-state occupation $N=0.05$. Solid curves show feasible evaluations of the two-qubit state bound of Eq.~\eqref{gendephdamp}. Circles are geometric $\Theta$ bounds for the same channels~\cite{b5}. Exact zero is used where the channel is entanglement breaking}\label{fig:2}
\end{figure}

\lead{A tighter bound when damping and dephasing coexist}
Bounding damping and dephasing independently discards information: their minimum accounts for whichever component is more restrictive, even though both act on the same qubit. Instead, choose a damping strength $\delta$, a residual phase-flip probability $q$, and a weight $t$ so that we can rewrite the dephasing-damping channel as follows~\cite{ED1}
\begin{align}
 \mathcal F_{g,p}&=t\mathcal A_\delta+(1-t)\mathcal D_q,\label{eq:mix}\\
 t\delta&=g,~~ t\sqrt{1-\delta}+(1-t)(1-2q)=c .\label{2conds}
\end{align}
These two conditions match the population transfer and coherence in Eq.~\eqref{eq:channel}, so the mixture agrees on every input, including an entangled one. Note that different values for the parameters $t$, $\delta$, and $q$ (collectively a `split') realize the same quantum channel $\mathcal{F}_{g,p}$. For $0<t<1$, the matching conditions in Eq.~\eqref{2conds} fix
both branch parameters once $t$ is chosen, i.e., $\delta=g/t$ and $q=q(t)$.

For any phase-covariant qubit channel $\mathcal N$, let
$\omega_x^{\mathcal N}=(\mathrm{id}_R\otimes\mathcal N)(\phi_x)$.
At fixed input population $x$, the largest gain in regularized REE
equals $E_R^\infty(\omega_x^{\mathcal N})$. We apply this result
to each branch, first with $\mathcal N=\mathcal A_\delta$ and then
with $\mathcal N=\mathcal D_q$.
% For a channel $\mathcal M$, write
% $\omega_x^{\mathcal M}=(\mathrm{id}_R\otimes\mathcal M)(\phi_x)$.
% At fixed input population $x$, the largest gain in $E_R^\infty$
% equals $E_R^\infty(\omega_x^{\mathcal M})$. 
For the damping branch,
Ref.~\cite{b1} gives the upper bound
\begin{equation}
  E_R^\infty(\omega_x^{\mathcal A_\delta})
  \le f_\delta(x)
  = h_2((1-\delta)x)-x h_2(\delta),
\end{equation}
where $h_2$ denotes the binary entropy in bits. For the dephasing
branch $\mathcal D_q$, with coherence multiplier $s=1-2q$, we may write~\cite{ED2}
\begin{equation}
  E_R^\infty(\omega_x^{\mathcal D_q})
  = j_s(x)
  = h_2(x)-h_2(\ell_s(x)),
\end{equation}
where
\begin{equation}
  \ell_s(x)
  = \tfrac12\bigl[1-\sqrt{1-4x(1-x)(1-s^2)}\bigr].
  \label{eq:app-ellM}
\end{equation}

A mixture averages the upper bounds on these gains, i.e., we have~\cite{ED3} 
\begin{equation}
    E_R^\infty(\omega_x^{\mathcal F_{g,p}}) \le U_x(t,\delta,q):=t f_\delta(x)+(1-t)j_{1-2q}(x).
\end{equation}
The input is prepared before the branch is chosen, so the \emph{same} $x$ occurs in both terms. Using Eq.~\eqref{eq:general}, we get $Q_2(\mathcal F_{g,p})\le \sup_{x} U_x(t,\delta,q)=\max_x U_x(t,\delta,q)$ for any split $(t,\delta,q)$, where the equality is due to the fact that $U_x$ is continuous on the compact $[0,1]$. Finally, we can take the infimum over all feasible splits realizing $\mathcal{F}_{g,p}$, getting the following bound
\begin{equation}
 \begin{split}
 Q_2(\mathcal F_{g,p})&\le U(g,p):=\inf_{\mathrm{feas.}(t,\delta,q)}\max_{0\le x\le1} U_x(t,\delta,q).
 \end{split}
 \label{eq:shared}
\end{equation}
Only one scalar ($t$) is needed to specify a feasible split. The bound recovers the imported damping converse at $p=0$ and the exact value $1-h_2(p)$ at $g=0$~\cite{b1,b3}. The single maximization retains the constraint that both branches
receive the same input. Maximizing the two terms separately would
allow their maximizing populations to differ and could give a
larger upper bound.

Figures~\ref{fig:0} and~\ref{fig:1} show that
Eq.~\eqref{eq:shared} improves on the geometric R\'enyi converse
of Refs.~\cite{b4,b5} in the mixed-noise regimes considered.
%Optimizing the channel mixture while matching both the decay probability and the coherence multiplier yields a substantial improvement over the componentwise bound. Requiring the two branches to share the same input population further tightens the result.
Figure~\ref{fig:1} also compares our bound with certified lower
bounds on the values of the converses in the hierarchy of Ref.~\cite[Prop.~6.1]{b7}, whose comparison channels
have the product form $\mathcal M^{\otimes k}$. At the points where
our bound lies below these certified thresholds, the improvement
holds for every number of copies $k\ge1$ and every order
$1<\alpha\le2$. Thus increasing the number of copies within this
hierarchy cannot remove the demonstrated separation. See Appendix~\ref{app:hierarchy} for details.

\lead{Thermal excitation}
A nonzero bath temperature permits transitions in both directions.
Let $\mathcal A_{\gamma,N}$ denote generalized amplitude damping
with relaxation strength $\gamma$ and equilibrium excited-state
population $N$~\cite{b2}. Combining this channel with independent
phase flips gives the generalized dephasing-damping channel
\begin{equation}
  \mathcal F_{\gamma,p,N}
  :=\mathcal D_p\circ\mathcal A_{\gamma,N}
   =\mathcal A_{\gamma,N}\circ\mathcal D_p,
  \label{eq:thermal-channel}
\end{equation}
where $0\le\gamma,N\le1$ and $0\le p\le1/2$. Its action on an
arbitrary input is
\begin{equation}
  \begin{pmatrix}1-x&z\\z^*&x\end{pmatrix}
  \longmapsto
  \begin{pmatrix}1-x'&cz\\cz^*&x'\end{pmatrix},
  ~~ x'=(1-\gamma)x+\gamma N,
\end{equation}
with phase-covariant parameters
\begin{equation}
  u=\gamma N,~~ d=\gamma(1-N),~~
  c=(1-2p)\sqrt{1-\gamma}.
  \label{eq:thermal-parameters}
\end{equation}
Thus the population relaxes toward $N$, while dephasing further
suppresses the coherence. Setting $N=0$ recovers the previous family,
$\mathcal F_{\gamma,p,0}=\mathcal F_{g,p}$ with $g=\gamma$.

We now apply Eq.~\eqref{eq:general} to
$\mathcal F_{\gamma,p,N}$. Sending the input half of the probe
$|\phi_x\rangle=\sqrt{1-x}|00\rangle+\sqrt{x}|11\rangle$
through this channel gives
$\omega_x=(\mathrm{id}_R\otimes\mathcal F_{\gamma,p,N})(\phi_x)$.
In the ordered basis $\{|00\rangle,|01\rangle,|10\rangle,|11\rangle\}$,
this output is
\begin{equation}
  \omega_x=
  \begin{pmatrix}
    (1-x)(1-u) & 0 & 0 & c\sqrt{x(1-x)}\\
    0 & (1-x)u & 0 & 0\\
    0 & 0 & xd & 0\\
    c\sqrt{x(1-x)} & 0 & 0 & x(1-d)
  \end{pmatrix},
  \label{eq:thermal-probe}
\end{equation}
where $u$, $d$ and $c$ are given in Eq.~\eqref{eq:thermal-parameters}. An upward jump transfers population
from $|00\rangle$ to $|01\rangle$, while a downward jump transfers
population from $|11\rangle$ to $|10\rangle$. The surviving
coherence remains in the $|00\rangle,|11\rangle$ block.

For each $x$, a separable comparison state $\xi_x$ gives
$E_R(\omega_x)\le D(\omega_x\Vert\xi_x)$. Combining this with
Eq.~\eqref{eq:general} yields the computable upper bound
\begin{equation}
  Q_2(\mathcal F_{\gamma,p,N})
  \le \sup_{0\le x\le1}E_R(\omega_x)
  \le \sup_{0\le x\le1}D(\omega_x\Vert\xi_x).\label{gendephdamp}
\end{equation}
Appendix~\ref{app:thermal} gives the explicit construction of the
comparison states and the evaluation of this bound. Optimizing
over the reference population produces the solid curves in
Fig.~\ref{fig:2}, which improve on the earlier upper bounds shown.

\begin{figure}[t]
\centering
\includegraphics[width=0.49\textwidth]{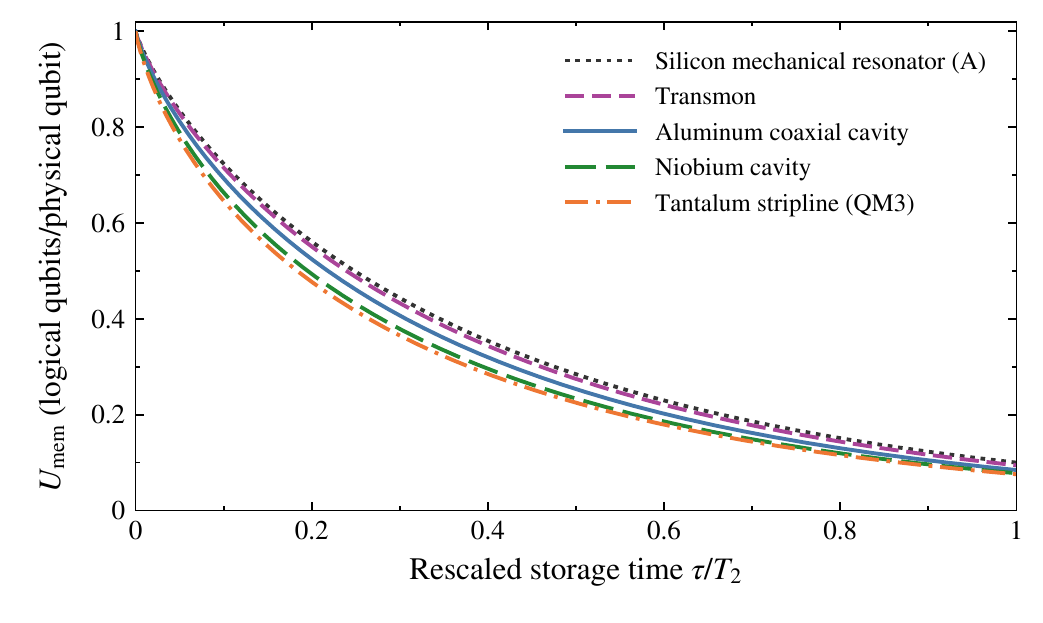}
\vspace{-0.5cm}
\caption{
Memory-capacity upper bound $U_{\mathrm{mem}}(\tau)$ of
Eq.~\eqref{eq:memory-capacity} versus the rescaled storage time
$\tau/T_2$, in logical qubits/physical qubit. The curves represent qubit-memory models based on reported
parameters for the following implementations: silicon mechanical resonator, device A (black dotted),
$T_1=19.3\,\mathrm{ms}$ and $T_2=0.064\,\mathrm{ms}$~\cite{Bozkurt2025,ED0};
transmon (purple dashed), $T_1=0.110\,\mathrm{ms}$ and
$T_2=0.016\,\mathrm{ms}$~\cite{Milul2023};
aluminum coaxial cavity (blue solid), $T_1=1.22\,\mathrm{ms}$ and
$T_2=0.72\,\mathrm{ms}$~\cite{Reagor2016};
niobium cavity (green long-dashed), $T_1=25.6\,\mathrm{ms}$ and
$T_2=34\,\mathrm{ms}$~\cite{Milul2023}; and
tantalum stripline, device QM3 (orange dash-dotted),
$T_1=1.44\,\mathrm{ms}$ and $T_2=2.68\,\mathrm{ms}$~\cite{Ganjam2024}. For oscillator implementations, the encoding is restricted to the $\{|0\rangle,|1\rangle\}$ Fock subspace. Curves evaluate independent exponential qubit-memory models using the reported central values. Here $T_2$ denotes free-evolution or Ramsey coherence, without echo enhancement; experimental
uncertainties are not propagated.
}
\label{fig:memory-limits}
\end{figure}

\lead{Ultimate limits of quantum memories}
% A quantum memory must preserve both the populations of its
% logical states and the coherence between them. These two
% properties are characterized by the relaxation time $T_1$
% and the coherence time $T_2$, respectively. 
A quantum memory must preserve an unknown qubit state,
including both its energy-basis populations and the coherence
between them. The relaxation time $T_1$ characterizes the
return of these populations toward equilibrium, while the
coherence time $T_2$ characterizes the decay of the
off-diagonal elements of the density matrix. A third timescale,
$T_\phi$, describes pure dephasing: loss of coherence caused
by phase fluctuations without population transfer.

For a qubit relaxing toward its ground state, write
$x(\tau)=\rho_{11}(\tau)$ and $z(\tau)=\rho_{01}(\tau)$.
Under independent exponential relaxation and pure dephasing,
and after removing a known phase rotation, their evolution is
\begin{align}
  x(\tau)&=e^{-\tau/T_1}x(0), \nonumber\\
  z(\tau)&=e^{-\tau/(2T_1)}e^{-\tau/T_\phi}z(0)
          =e^{-\tau/T_2}z(0).\label{QMbasicM}
\end{align}
Thus $T_1$ is the time over which the excited-state population
falls to $1/e$ of its initial value, whereas $T_2$ is the
corresponding decay time of the coherence. Relaxation itself
also destroys coherence, so the rates satisfy
\begin{equation}
  \frac{1}{T_2}
  =\frac{1}{2T_1}+\frac{1}{T_\phi}.
\end{equation}
Consequently, $T_2\le2T_1$, with equality when pure dephasing
is absent ($T_\phi=\infty$). 

For a fixed storage time $\tau$, the memory defines a quantum
channel $\mathcal M_\tau$ mapping the state written into the
memory to the state available at readout. Its two-way-assisted
quantum capacity $Q_2(\mathcal M_\tau)$ quantifies the asymptotic
number of logical qubits recoverable per physical storage use,
with vanishing error and the allowed classical assistance.
It therefore provides an upper limit on the quantum information
that can be reliably ``transmitted in time'' through the memory.

% In applying this bound to storage, all quantum information
% retained across the storage interval must pass through the
% counted storage uses. Local operations describe encoding
% and recovery.

Suppose physical qubits are loaded at a rate $R_{\mathrm{in}}$
and released after a storage interval $\tau$, with sufficient
memory cells to sustain this operation. For independent storage
noise, the asymptotically reliable logical output rate satisfies
\begin{equation}
  R_{\mathrm{out}}
  \le R_{\mathrm{in}}\,Q_2(\mathcal M_\tau).
  %\le R_{\mathrm{in}}\,U_{\mathrm{mem}}(\tau).
\end{equation}
Here $R_{\mathrm{in}}$ counts physical qubits stored per second,
whereas $R_{\mathrm{out}}$ counts logical qubits reliably
recovered per second. The storage interval introduces a delay
$\tau$, while the capacity bound constrains the achievable
information throughput (logical qubits out per physical qubit in).

Under the standard model in Eq.~\eqref{QMbasicM}, the quantum memory channel can be written as $\mathcal M_\tau(\rho)=\mathcal F_{g(\tau),p(\tau)}(\rho)$
% \begin{equation}
%   \mathcal N_\tau(\rho)
%   =\mathcal F_{g(\tau),p(\tau)}(\rho)
%   =\bigl(\mathcal D_{p(\tau)}\circ
%          \mathcal A_{g(\tau)}\bigr)(\rho),
% \end{equation}
with damping and dephasing probabilities
\begin{align}
  g(\tau)=1-e^{-\tau/T_1},~~p(\tau)=\frac{1-e^{-\tau/T_\phi}}{2},
  \label{eq:memory-parameters}
\end{align}
so the resulting coherence multiplier is $c(\tau)=e^{-\tau/T_2}$. Using Eq.~\eqref{eq:shared} we can write the storage-rate ceiling:
\begin{equation}
  Q_2(\mathcal{M}_\tau)
  \le U_{\mathrm{mem}}(\tau)
  :=U\bigl(g(\tau),p(\tau)\bigr).
  \label{eq:memory-capacity}
\end{equation}

Figure~\ref{fig:memory-limits} evaluates this ceiling using experimental values for relaxation and coherence times. The horizontal axis $\tau/T_2$ compares equal fractions of each memory's coherence time; at fixed $\tau/T_2$, the curves depend
only on $T_2/T_1$. Equal horizontal coordinates therefore
generally correspond to different physical storage times. These upper bounds allow ideal encoding and readout, so
additional imperfections in these operations can only
reduce the achievable storage rates. Note that thermal excitation can be included using Eq.~\eqref{gendephdamp}. At fixed
relaxation and dephasing strengths, the zero-temperature
ceiling remains valid~\cite{ED4}. For oscillator
implementations, thermal leakage outside the
$\{|0\rangle,|1\rangle\}$ subspace or control during storage
requires a separately justified effective channel.

% Thermal excitation
% can also be incorporated through the generalized
% dephasing-damping memory channel, using the upper bound
% in Eq.~\eqref{gendephdamp}. However, the zero-temperature ceiling remains valid when thermal excitation is included, at fixed relaxation and dephasing strengths~\cite{ED4}.

\lead{Conclusion}
We have derived upper bounds on the two-way quantum
capacity of phase-covariant qubit channels by reducing
their maximal regularized entanglement gain to a
two-qubit probe. Retaining the common input population
of damping and dephasing strengthens the converse,
with certified improvements over earlier bounds and
an entire product-comparator hierarchy. Applied to
exponential quantum-memory models, the results turn
relaxation and coherence times into fundamental limits
on write--readout efficiency and reliable logical
throughput, including thermal excitation and allowing
ideal encoding and recovery. Closing the remaining
gap to achievable rates will require improved storage
codes or tighter converses.

\smallskip
\textbf{Acknowledgments.~}
Under the author's direction, OpenAI's ChatGPT (GPT-6 Astra) and Anthropic's Claude (Opus 5.5) were used to generate and develop candidate mathematical derivations and proofs and to improve the manuscript's presentation. The author independently verified the AI-assisted mathematical content, revised it where necessary, and takes full responsibility for the accuracy and scientific content of the work.

\onecolumngrid
\clearpage
\begin{center}
{\large\bfseries Appendices}\\[4pt]
\end{center}
{\normalsize The appendices provide preliminary tools (Appendix~\ref{app:tools}), the proof of the general
phase-covariant bound (Appendix~\ref{app:sector}), the comparison with the product-comparator hierarchy
(Appendix~\ref{app:hierarchy}), the thermal-state extension
(Appendix~\ref{app:thermal}), and the numerical methods (Appendix~\ref{app:numerics}).}
\vspace{8pt}
\twocolumngrid
\appendix
\setcounter{secnumdepth}{2}

\section{Preliminary tools} % Entanglement accounting for an adaptive protocol}
\label{app:tools}

\paragraph*{Relative entropy and the laboratory cut.}
For density operators on systems held by Alice and Bob, let
$D(\rho\Vert\sigma)=\mathrm{Tr}\,\rho(\log_2\rho-\log_2\sigma)$,
with value $+\infty$ when the support condition fails. The relative
entropy of entanglement (REE) and its regularization are
\begin{align}
 E_R(\rho)=\inf_{\xi\in\mathrm{SEP}}D(\rho\Vert\xi),~~E_R^\infty(\rho)=\lim_{r\to\infty}\frac{E_R(\rho^{\otimes r})}{r}.
 \label{eq:app-ree}
\end{align}
The separable set refers to the current cut between the two laboratories.
Subadditivity ensures the limit exists. REE is convex, is
subadditive on tensor products, and is nonincreasing on average under a
local measurement whose outcome is recorded~\cite{b12}. These properties
allow us to count entanglement even when the parties choose later inputs
in response to earlier classical messages.

Let $X$ and $Y$ denote the local memories held by Alice and Bob,
respectively. Each memory may contain quantum systems retained from
earlier steps as well as a classical record of measurement outcomes
and messages sent or received. We take all local registers, including classical records, to be finite dimensional for each finite protocol, with
no fixed bound on their dimensions. These dimensions may
grow with the number of channel uses. Before a use, Alice holds $XA$ and Bob holds $Y$.  After the channel $\mathcal N:A\to B$, Bob holds $BY$ and Alice holds $X$.
The input qubit $A$ may be entangled with the quantum part of Alice's memory $X$.
With $\sigma=(\mathrm{id}_{XY}\otimes\mathcal N)(\rho_{XAY})$, define
\begin{equation}
 \Delta_{\mathcal N}(\rho)=
 E_R^\infty(X:BY)_{\sigma}-E_R^\infty(XA:Y)_\rho .
 \label{eq:app-gain}
\end{equation}
If this difference is at most $G$ on each input, $n$ uses yield a
retained state $\zeta_n$ with 

\begin{equation}
 E_R^\infty(\zeta_n)\le nG.\label{nGbound}   
\end{equation}
(We will specify the expression of $G$ afterwards.)

To see why the bound in Eq.~\eqref{nGbound} holds for an adaptive protocol, track the
entanglement across Alice's and Bob's laboratories throughout the
protocol. Before the first transmission, their joint state is
separable across this partition, so their initial shared entanglement
is zero. Before each subsequent transmission, Alice and Bob may use
all previous measurement outcomes and classical messages to prepare
the next input. When the classical transcript is included in their
local memories, this preparation is an LOCC map and therefore cannot
increase $E_R^\infty$.

For the $i$th transmission, write $\rho_i$ and $\sigma_i$ for the
joint states immediately before and after the channel use,
respectively. The gain bound applies to every $\rho_i$, including
states in which Alice and Bob already share entanglement from
earlier rounds. Hence
$E_R^\infty(\sigma_i)-E_R^\infty(\rho_i)\le G$.
Between transmissions, Alice and Bob use LOCC to transform
$\sigma_i$ into the next input state $\rho_{i+1}$, so
$E_R^\infty(\rho_{i+1})\le E_R^\infty(\sigma_i)$.
Since the initial state is separable and the final LOCC step cannot
increase entanglement, the unconditional retained state $\zeta_n$
satisfies
\begin{equation}
  E_R^\infty(\zeta_n)
  \le \sum_{i=1}^{n}
      \bigl[E_R^\infty(\sigma_i)-E_R^\infty(\rho_i)\bigr]
  \le nG .
\end{equation}

To relate the entanglement bound in Eq.~\eqref{nGbound} to $Q_2$, consider an $n$-use protocol
whose target is a maximally entangled state of Schmidt rank $M_n$.
The target contains $\log_2 M_n$ ebits, so the protocol aims to
generate entanglement at a rate of $(\log_2 M_n)/n$ ebits per channel
use. 

Let $\widehat{\zeta}_n=\Lambda_n(\zeta_n)$ denote the
decoded state on the target registers, where $\Lambda_n$
is an LOCC map. Define the target-test acceptance probability
by
\begin{equation}
  a_n=\operatorname{Tr}
  \bigl(\Phi_{M_n}\widehat{\zeta}_n\bigr),
\end{equation}
where $\Phi_{M_n}$ is the projector onto the target
maximally entangled state. Both $\zeta_n$ and
$\widehat{\zeta}_n$ are unconditional states, including
all failure branches.

A rate $R$ is achievable if there is a sequence of such protocols
for which the acceptance probability $a_n$ tends to one and
$\liminf_{n\to\infty}(\log_2 M_n)/n \ge R$. The two-way assisted
quantum capacity $Q_2$ is the supremum of these achievable rates. Consider again the state $\zeta_n$, retained by Alice and Bob at the end of
the protocol. The entanglement test of Ref.~\cite[App.~D]{b1} and
the bound $G$ in Eq.~\eqref{nGbound} give
\begin{equation}
  a_n \log_2 M_n - h_2(a_n)
  \le E_R^\infty(\zeta_n) \le nG .
\end{equation}
Dividing by $n$ and taking $n\to\infty$, with $a_n\to 1$, yields
$\limsup_{n\to\infty}(\log_2 M_n)/n \le G$. Thus every achievable
rate satisfies $R\le G$, and hence $Q_2\le G$.

\paragraph*{Channel simulation.}
Suppose a channel use can be implemented by LOCC given a shared resource
state $J$. Subadditivity and monotonicity bound the entanglement added by
that use by $E_R(J)$ for ordinary REE, or by $E_R^\infty(J)$ for its regularization.
% For dephasing and Pauli channels, the teleportation simulation of Ref.~\cite{b3} uses the normalized Choi state.
Let us better explain this. Suppose Alice and Bob can simulate one use of $\mathcal N=\mathcal N_{A\to B}$
by LOCC using a shared resource state $J=J_{A'B'}$, where Alice holds
$A'$ and Bob holds $B'$. For every joint input $\rho_{XAY}$, the
output is then
\begin{align}
  &\sigma_{XBY}
  = (\mathrm{id}_X \otimes \mathcal N_{A\to B} \otimes
     \mathrm{id}_Y)(\rho_{XAY}) \nonumber
  \\&= \Lambda_{\mathrm{LOCC}}(\rho_{XAY}\otimes J_{A'B'}).
\end{align}
Let $E$ denote either $E_R$ or $E_R^\infty$. By LOCC monotonicity
and then subadditivity, we may write
\begin{equation}
  \begin{aligned}
    E(X{:}BY)_\sigma
    &\le E(XAA'{:}YB')_{\rho\otimes J} \\
    &\le E(XA{:}Y)_\rho + E(A'{:}B')_J .
  \end{aligned}
\end{equation}
Thus the entanglement gain in one use is at most $E(A'{:}B')_J$,
even if Alice and Bob already share entanglement in $\rho_{XAY}$. For qubit dephasing and Pauli channels, the teleportation simulation
of Ref.~\cite{b3} uses the normalized Choi state
\begin{equation}
  J_{\mathcal N}
  = (\mathrm{id}_{A'}\otimes\mathcal N_{A\to B'})
    (|\Phi_2\rangle\langle\Phi_2|),~~  |\Phi_2\rangle_{A'A}=\frac{|00\rangle+|11\rangle}{\sqrt{2}} .
\end{equation}
Hence one may take $G=E_R^\infty(J_{\mathcal N})$ in the adaptive
capacity bound, giving
$Q_2(\mathcal N)\le E_R^\infty(J_{\mathcal N})
\le E_R(J_{\mathcal N})$.

For the general phase-covariant channel, a simulation is available
after fixing the total input excitation. We discuss this and the associated sector resource afterwards.

\section{Population-resolved converse for a phase-covariant channel}
\label{app:sector}
Let $\rho_A=\operatorname{Tr}_{XY}\rho_{XAY}$ and
$x=\langle 1|\rho_A|1\rangle$, the probability that the input qubit is
excited. Consider $r$ independent copies of this same pre-use state,
$\rho_{XAY}^{\otimes r}$. For a computational basis string
$s=(s_1,\ldots,s_r)\in\{0,1\}^r$, its Hamming weight
$|s|=\sum_{i=1}^r s_i$ counts the excited qubits. The projector onto
the sector with exactly $m$ excitations is therefore
\begin{equation}
  P_m=\sum_{\substack{s\in\{0,1\}^r\\ |s|=m}}
       |s\rangle\langle s|,~~ m=0,\ldots,r .\label{ProjPm}
\end{equation}
Measuring $\{P_m\}_{m=0}^r$ on the input qubits reveals only the total
excitation number and preserves coherence between strings of the same
weight. Since the reduced input state is $\rho_A^{\otimes r}$, each
weight-$m$ string has diagonal probability $x^m(1-x)^{r-m}$.
Summing over the $\binom{r}{m}$ such strings gives
\begin{equation}
  p_m:=\Pr(m)=\operatorname{Tr}\!\left(P_m\rho_A^{\otimes r}\right)
        =\binom{r}{m}x^m(1-x)^{r-m}.\label{probProjPm}
\end{equation}

Define $T$ as an arbitrary operator on the $r$ input qubits
$A^r=A_1\cdots A_r$. For the $r$ independent copies considered above,
the reduced input state is $T=\rho_A^{\otimes r}$. We define a corresponding pinching operator 
\begin{equation}
   \mathcal P_A(T)=\sum_{m=0}^{r} P_mTP_m. \label{PinchingOP} 
\end{equation}
This is equivalent to an average over
a common phase rotation on all $r$ qubits. To show this, let $U_\phi=|0\rangle\langle 0|+e^{i\phi}|1\rangle\langle 1|$.
Applying the same phase rotation to all $r$ input qubits multiplies
each computational basis string $|s\rangle$ by $e^{i\phi|s|}$, where
$|s|$ is its Hamming weight. Thus
\begin{equation}
  U_\phi^{\otimes r}=\sum_{m=0}^r e^{im\phi}P_m .
\end{equation}
Under this rotation, the block $P_m T P_n$ acquires the phase
$e^{i(m-n)\phi}$. Since
$\int_0^{2\pi} e^{i(m-n)\phi}\,d\phi/(2\pi)=\delta_{mn}$,
averaging over a uniformly distributed common phase gives
\begin{equation}
  \begin{aligned}
    \int_0^{2\pi}\frac{d\phi}{2\pi}\,
      U_\phi^{\otimes r} T (U_\phi^{\otimes r})^\dagger
    &= \sum_{m,n=0}^r \delta_{mn} P_m T P_n \\
    &= \sum_{m=0}^r P_m T P_m
     = \mathcal P_A(T).
  \end{aligned}
\end{equation}
The average therefore removes coherences between different total
excitation numbers while preserving all coherences within each sector.

Now we can show that phase covariance gives
\begin{equation}
 \mathcal N^{\otimes r}\circ\mathcal P_A
 =\mathcal P_B\circ\mathcal N^{\otimes r}.
 \label{eq:app-pinching-commutes}
\end{equation}

In fact, let $U_{\phi,A}$ and $U_{\phi,B}$ denote the same energy-basis phase
rotation on the input and output qubits, respectively. Phase covariance
for one use implies that, for every operator $T$ on the $r$ inputs,
\begin{equation}
  \mathcal N^{\otimes r}\!\left(V_{\phi,A} T V_{\phi,A}^\dagger\right)
  = V_{\phi,B}\,\mathcal N^{\otimes r}(T)\,V_{\phi,B}^\dagger,
\end{equation}
where $V_{\phi,A}=U_{\phi,A}^{\otimes r}$ and
$V_{\phi,B}=U_{\phi,B}^{\otimes r}$. Averaging both sides over the
common phase $\phi$ and using linearity gives
\begin{equation}
  \begin{aligned}
    \mathcal N^{\otimes r}\!\left(\mathcal P_A(T)\right)
    &= \int_0^{2\pi}\frac{d\phi}{2\pi}\,
       V_{\phi,B}\,\mathcal N^{\otimes r}(T)\,V_{\phi,B}^\dagger \\
    &= \mathcal P_B\!\left(\mathcal N^{\otimes r}(T)\right),
  \end{aligned}
\end{equation}
where $\mathcal P_B$ pinches the output qubits into sectors of fixed
total output excitation. Since the equality holds for every $T$, we get Eq.~\eqref{eq:app-pinching-commutes}.

\paragraph*{The resource inside one sector.}
Let $D_m=\binom rm$ and define the maximally entangled vector on the
sector and a copy at the reference,
\begin{align}
 |\Phi_m\rangle&=D_m^{-1/2}\sum_{|z|=m}|z\rangle_R|z\rangle_{A^r},\\
 J_{r,m}&=(\mathrm{id}_R\otimes\mathcal N^{\otimes r})(\Phi_m),~\Phi_m=|\Phi_m\rangle \langle\Phi_m|.
 \label{eq:app-sector-resource}
\end{align}
Proposition~2 of Ref.~\cite{b1} gives an exact simulation by LOCC on
this sector, including inputs entangled with arbitrary spectator systems.
The independent qubit phase flips distinguish the basis strings and
permutations connect all strings of the same weight. 

To recall the simulation
 protocol, let $\mathcal H_m$ be the input sector of
weight $m$, of dimension $D_m$. Let $G_r$ be the finite
group generated by the single-qubit phase flips and permutations of
the $r$ qubits\footnote{The group $G_r=(\mathbb Z_2)^r\rtimes S_r$ acts by independent
phase flips and permutations of the qubits. To write its action
explicitly, let $a=(a_1,\ldots,a_r)\in\{0,1\}^r$ specify the phase
flips, and let $\pi\in S_r$ specify the permutation. For a basis
string $s=(s_1,\ldots,s_r)$ of weight $m$, define
$(\pi s)_i=s_{\pi^{-1}(i)}$. Applying the flips first and the
permutation second gives
\begin{equation}
  U_g|s\rangle
  = \Pi_\pi\!\left(\bigotimes_{i=1}^r Z^{a_i}\right)|s\rangle
  = (-1)^{\sum_i a_i s_i}\,|\pi s\rangle .\nonumber
\end{equation}
The sign records how many occupied sites receive a phase flip.
The permutation moves those excitations among the sites while
preserving their total number, so $U_g$ acts within $\mathcal H_m$. For example, the one-excitation sector of two qubits is spanned by
$|10\rangle$ and $|01\rangle$. A phase flip on the first qubit and
a swap act on a general vector in this sector as
\begin{align}
  (Z\otimes I)(\alpha|10\rangle+\beta|01\rangle)
    &= -\alpha|10\rangle+\beta|01\rangle, \nonumber\\
  \Pi_{(12)}(\alpha|10\rangle+\beta|01\rangle)
    &= \alpha|01\rangle+\beta|10\rangle.\nonumber
\end{align}
The same reasoning shows why the action is irreducible for general
$r$ and $m$. Any operator commuting with every phase flip must be
diagonal in the string basis, since two distinct strings differ at
some site. If it also commutes with every permutation, its diagonal
entries must agree, since a permutation can carry any weight-$m$
string to any other. Hence only scalar multiples of the identity
on $\mathcal H_m$ commute with the full group action. Recall that, by Schur's lemma, the action of $G_r$ on $\mathcal H_m$ is
irreducible if and only if every operator on $\mathcal H_m$ that
commutes with all $U_g$ is a scalar multiple of the identity.
}. Write $U_g$ for its action on $\mathcal H_m$ and $V_g$
for the same operation on Bob's full output space $B^r$. Averaging
over the phase flips removes $|z\rangle\langle z'|$ whenever
$z\ne z'$, and averaging over permutations distributes each diagonal
term uniformly over all weight-$m$ strings. Thus, for $|z|=|z'|=m$,
\begin{equation}
  \frac{1}{|G_r|}\sum_{g\in G_r}
  U_g |z\rangle\langle z'| U_g^\dagger
  = \delta_{z,z'}\,\frac{P_m}{D_m}.
\end{equation}

Alice and Bob share one copy of the sector Choi state $J_{r,m}$
from Eq.~\eqref{eq:app-sector-resource}. Alice holds its reference
register $R$, and Bob holds $B^r$. Alice measures the input $A^r$
together with $R$ using the effects
\begin{equation}
  M_g=\frac{D_m^2}{|G_r|}\,|\beta_g\rangle\langle\beta_g|,
  ~~
  |\beta_g\rangle=(U_g^\dagger\otimes I_R)|\Phi_m\rangle_{A^rR}.
\end{equation}
The group average above gives $\sum_g M_g=I$ on the two sector
registers, so these effects form a complete measurement\footnote{The teleportation measurement uses the unitaries $U_g$
for two reasons. First, their action on the weight-$m$ sector is
irreducible, so averaging any operator $T$ on that sector gives
$|G_r|^{-1}\sum_g U_g T U_g^\dagger
=(\operatorname{Tr}T)P_m/D_m$. This identity ensures that Alice's
measurement effects sum to the identity. 
%The common phase rotations alone would be insufficient when $D_m>1$, since each acts as the same scalar $e^{im\phi}$ on every vector in the sector. 
Second, teleportation outcome $g$ introduces a known input unitary $U_g$.
Channel covariance will turn it into the output unitary $V_g$, which
Bob undoes by applying $V_g^\dagger$. Thus every outcome gives the
desired channel output exactly.}.

To see what Bob must correct, let $\tau_{SA^r}$ be any input
supported on $\mathcal H_m$, where $S$ collects all spectator
systems, and write
\begin{equation}
 \omega_{SB^r}=(\mathrm{id}_S\otimes\mathcal N^{\otimes r})(\tau)   
\end{equation}
for the desired output\footnote{Note that here $S$ denotes all systems left untouched by the simulation.
In our protocol, $S=X^rY^r$ collects Alice's and Bob's local
memories, including their classical transcripts. These memories
may be correlated or entangled with the input $A^r$.}. Alice's outcome $g$ has probability
$1/|G_r|$. By the teleportation identity and channel covariance,
the normalized state conditioned on $g$ is
\begin{equation}
  \begin{aligned}
    \omega^{(g)}_{SB^r}
    &= (\mathrm{id}_S\otimes\mathcal N^{\otimes r})
       \bigl[(I_S\otimes U_g)\tau(I_S\otimes U_g^\dagger)\bigr] \\
    &= (I_S\otimes V_g)\,\omega_{SB^r}\,
       (I_S\otimes V_g^\dagger).
  \end{aligned}
\end{equation}
Alice sends $g$ to Bob, who applies $V_g^\dagger$ to $B^r$.
Every outcome therefore gives the desired joint state $\omega_{SB^r}$,
including its correlations with the spectators.

\iffalse
Note that here $S$ denotes all systems left untouched by the simulation.
In our protocol, $S=X^rY^r$ collects Alice's and Bob's local
memories, including their classical transcripts. These memories
may be correlated or entangled with the input $A^r$. Exact
simulation therefore requires reproducing the joint output
\begin{equation}
  \omega_{SB^r}
  = (\mathrm{id}_S\otimes\mathcal N^{\otimes r})(\tau_{SA^r})
\end{equation}
for every joint state $\tau_{SA^r}$ whose input $A^r$ is supported
on the weight-$m$ sector. The identity map $\mathrm{id}_S$ expresses
that the memories remain in their respective laboratories and are
left untouched during this channel use.
\fi

In more detail, to see how the measurement produces the conditional state, let $C$
denote the input copy used to construct the resource
$J_{r,m}=(\mathrm{id}_R\otimes\mathcal N^{\otimes r})(\Phi_{m,RC})$.
First consider a pure input $|\psi\rangle$ in the weight-$m$ sector.
Since $\langle\beta_g|=\langle\Phi_m|(U_g\otimes I_R)$, the
teleportation identity gives
\begin{equation}
  (\langle\beta_g|_{A^rR}\otimes I_C)
  (|\psi\rangle_{A^r}\otimes|\Phi_m\rangle_{RC})
  = \frac{1}{D_m}\,U_g|\psi\rangle_C .
\end{equation}
Thus Alice's measurement transfers the input to $C$ with a known
rotation $U_g$. The factor $D_m^{-2}$ in the squared norm combines
with the prefactor $D_m^2/|G_r|$ in $M_g$, so outcome $g$ has
probability $1/|G_r|$. The same identity holds with a spectator
system $S$ by inserting $I_S$, and it extends to mixed inputs by
linearity. Hence, for an input $\tau_{SA^r}$, the normalized state
on $SC$ conditioned on $g$, before applying the channel to $C$, is
\begin{equation}
  \tau_g=(I_S\otimes U_g)\tau(I_S\otimes U_g^\dagger).
\end{equation}

Alice's measurement acts on $A^rR$, whereas the channel used to
construct $J_{r,m}$ acts on $C$. Their order can therefore be
exchanged when calculating the conditional output. Writing
$\omega_{SB^r}=(\mathrm{id}_S\otimes\mathcal N^{\otimes r})(\tau)$,
we obtain
\begin{equation}
  \begin{aligned}
    \omega^{(g)}_{SB^r}
    &= (\mathrm{id}_S\otimes\mathcal N^{\otimes r})(\tau_g) \\
    &= (I_S\otimes V_g)\,\omega_{SB^r}\,(I_S\otimes V_g^\dagger).
  \end{aligned}
\end{equation}
The second equality is channel covariance: applying $U_g$ before
the channel has the same effect as applying $V_g$ after it\footnote{Covariance under $U_g$ follows from single-qubit phase
covariance and the tensor-product form of $\mathcal N^{\otimes r}$.
Since $Z=U_{\pi}$, phase covariance on each qubit gives
$\mathcal N^{\otimes r}(Z^a\rho Z^a)
=Z^a\mathcal N^{\otimes r}(\rho)Z^a$
for every pattern of phase flips
$Z^a=\bigotimes_{i=1}^r Z^{a_i}$, with $a_i\in\{0,1\}$.
Moreover, permuting the inputs by $\Pi$ permutes the outputs by the
same $\Pi$, since each qubit undergoes the same channel. Combining
these identities gives covariance under $W_g=\Pi Z^a$. This unitary
preserves Hamming weight, so its restriction to the weight-$m$ input
sector defines $U_g$. Thus, for every $\rho$ supported on that sector,
$\mathcal N^{\otimes r}(U_g\rho U_g^\dagger)
=V_g\mathcal N^{\otimes r}(\rho)V_g^\dagger$,
where $V_g=\Pi Z^a$ acts on the full output space because the channel
can change the excitation number.}. Bob
therefore recovers $\omega_{SB^r}$ by applying $V_g^\dagger$.

Let us now introduce an excitation-number measurement on Alice's side as a tool for the proof. Alice measures the total excitation number of the $r$ input
qubits $A^r$ using the projectors $\{P_m\}_{m=0}^r$ defined in Eq.~\eqref{ProjPm}. For the joint input $\rho_{XAY}^{\otimes r}$, outcome $m$ occurs
with probability $p_m$ as in Eq.~\eqref{probProjPm}.
Conditioned on an outcome with $p_m>0$, the joint state is
\begin{equation}
  \rho_m=\frac{P_m\rho_{XAY}^{\otimes r}P_m}{p_m},
\end{equation}
where $P_m$ acts as the identity on the memories $X^rY^r$.
The input qubits are now supported on the weight-$m$ sector.
On this branch, Alice and Bob can therefore simulate
$\mathcal N^{\otimes r}$ by LOCC using $J_{r,m}$, so the increase
in ordinary REE from the conditional input $\rho_m$ to its channel
output is at most $E_R(J_{r,m})$.

To return to the original protocol, let
$\sigma=\widehat{\mathcal N}(\rho_{XAY})$ be the output of one
unmeasured channel use, where
$\widehat{\mathcal N}=\mathrm{id}_X\otimes\mathcal N_{A\to B}
\otimes\mathrm{id}_Y$ includes the local memories. For $r$ independent
copies, the unmeasured output is therefore $\sigma^{\otimes r}$. Now consider the auxiliary measurement on the input. If outcome $m$
has probability $p_m$ and conditional input $\rho_m$, then
$p_m\rho_m=P_m^A\rho_{XAY}^{\otimes r}P_m^A$, where $P_m^A$
projects $A^r$ onto its weight-$m$ sector and acts as the identity
on the memories. Discarding the measurement outcome gives the
average output
\begin{align}
  \overline{\sigma}_r
  &= \sum_{m:p_m>0} p_m\,\widehat{\mathcal N}^{\otimes r}(\rho_m)
     \nonumber\\
  &= \widehat{\mathcal N}^{\otimes r}\!
     \left(\sum_{m=0}^r P_m^A\rho_{XAY}^{\otimes r}P_m^A\right)
     \nonumber\\
  &= \widehat{\mathcal N}^{\otimes r}\!
     \left(\mathcal P_A(\rho_{XAY}^{\otimes r})\right).
\end{align}
The second equality follows from linearity. Phase covariance now
allows us to move the pinching from the input to the output using
Eq.~\eqref{eq:app-pinching-commutes}. Hence
\begin{equation}
  \overline{\sigma}_r
  = \mathcal P_B(\sigma^{\otimes r})
  = \sum_{k=0}^r P_k^B\,\sigma^{\otimes r}\,P_k^B .
\end{equation}
Here $k$ labels the output excitation number, which can differ from
the input measurement outcome $m$ because the channel can exchange
energy with its environment. The equality holds after averaging over
$m$ and does not require excitation-number conservation on each branch.

Since there are $r+1$ excitation
sectors, the pinching bound gives
\begin{equation}
  0 \le E_R(\sigma^{\otimes r})
       - E_R\bigl(\mathcal P_B(\sigma^{\otimes r})\bigr)
    \le \log_2(r+1).\label{ERlog2}
\end{equation}
Thus, according to Eq.~\eqref{ERlog2}, Alice's auxiliary measurement changes the output REE by at most
$\log_2(r+1)/r$ per copy, which vanishes as $r\to\infty$. The proof of Eq.~\eqref{ERlog2} is as follows. 

\noindent \textbf{Proof.~}Since $\overline{\sigma}_r=\mathcal P_B(\sigma^{\otimes r})$ is
obtained by a local operation on Bob's qubits, LOCC monotonicity gives
$E_R(\overline{\sigma}_r)\le E_R(\sigma^{\otimes r})$, which is the lower bound in Eq.~\eqref{ERlog2}. For the upper bound, let $\xi_r$ be a separable state attaining
$E_R(\overline{\sigma}_r)=D(\overline{\sigma}_r\Vert\xi_r)$.
We may choose $\xi_r$ to be block diagonal in Bob's excitation
sectors. Indeed, $\mathcal P_B(\xi_r)$ is also separable, and since
$\mathcal P_B(\overline{\sigma}_r)=\overline{\sigma}_r$, data
processing gives
\begin{equation}
  D\bigl(\overline{\sigma}_r\Vert\mathcal P_B(\xi_r)\bigr)
  \le D(\overline{\sigma}_r\Vert\xi_r).
\end{equation}
For this choice of $\xi_r$, both $\log_2\xi_r$ and
$\log_2\overline{\sigma}_r$ are block diagonal on their supports.
Their expectation values are therefore the same in $\sigma^{\otimes r}$
and $\overline{\sigma}_r$, since pinching preserves all diagonal
blocks. To see this explicitly, let $L$ be any operator that is block diagonal
in Bob's excitation sectors. Then $L=\sum_{k=0}^r P_k^B L P_k^B$,
so cyclicity of the trace gives
\begin{align}
  \operatorname{Tr}(\sigma^{\otimes r}L)
  &= \sum_{k=0}^r
     \operatorname{Tr}\!\left(\sigma^{\otimes r}P_k^B L P_k^B\right)
     \nonumber\\
  &= \sum_{k=0}^r
     \operatorname{Tr}\!\left(P_k^B\sigma^{\otimes r}P_k^B L\right)
     \nonumber\\
  &= \operatorname{Tr}(\overline{\sigma}_r L).
\end{align}
Thus the expectation of $L$ depends only on the diagonal blocks
$P_k^B\sigma^{\otimes r}P_k^B$, all of which are preserved by
pinching. Applying this identity to $L=\log_2\xi_r$ and to
$L=\log_2\overline{\sigma}_r$, with the logarithms taken on their
respective supports, shows that each has the same expectation in
$\sigma^{\otimes r}$ and $\overline{\sigma}_r$. In particular, by taking $L=\log_2\overline{\sigma}_r-\log_2\xi_r$ in the trace
identity above, we get:
\begin{align}
  &D(\sigma^{\otimes r}\Vert\xi_r)
   -D(\sigma^{\otimes r}\Vert\overline{\sigma}_r) \nonumber\\
  &\quad = \operatorname{Tr}\!\left[
    \sigma^{\otimes r}
    (\log_2\overline{\sigma}_r-\log_2\xi_r)\right] \nonumber\\
  &\quad = \operatorname{Tr}\!\left[
    \overline{\sigma}_r
    (\log_2\overline{\sigma}_r-\log_2\xi_r)\right] \nonumber\\
  &\quad = D(\overline{\sigma}_r\Vert\xi_r).
\end{align}
Rearranging and using the optimality of $\xi_r$ for
$E_R(\overline{\sigma}_r)$ yields
\begin{equation}
  D(\sigma^{\otimes r}\Vert\xi_r)
  = D(\sigma^{\otimes r}\Vert\overline{\sigma}_r)
    + E_R(\overline{\sigma}_r).
\end{equation}
The latter result enables us to write the following bound
\begin{align}
  E_R(\sigma^{\otimes r})
  &\le D(\sigma^{\otimes r}\Vert\xi_r) \nonumber\\
  % &= D(\sigma^{\otimes r}\Vert\overline{\sigma}_r)
  %    +D(\overline{\sigma}_r\Vert\xi_r) \nonumber\\
  &= D(\sigma^{\otimes r}\Vert\overline{\sigma}_r)
     +E_R(\overline{\sigma}_r).
\end{align}
Thus, it remains to bound $D(\sigma^{\otimes r}\Vert\overline{\sigma}_r)$.
Set $K=r+1$ and define
$W=\sum_{k=0}^r e^{2\pi i k/K}P_k^B$. Averaging over the $K$
powers of $W$ removes the blocks connecting distinct excitation
sectors, so
\begin{equation}
  \overline{\sigma}_r
  =\frac{1}{K}\sum_{\ell=0}^{K-1}
    W^\ell\sigma^{\otimes r}(W^\ell)^\dagger .
\end{equation}
The $\ell=0$ term is $\sigma^{\otimes r}/K$, and every other term
is positive. Hence $\sigma^{\otimes r}\le K\overline{\sigma}_r$.
By operator monotonicity of the logarithm, we get\footnote{In fact, since the logarithm is operator monotone, for every $\varepsilon>0$
we have $\log_2(\sigma^{\otimes r}+\varepsilon I)
  \le \log_2(K\overline{\sigma}_r+\varepsilon I)$. Taking the expectation in $\sigma^{\otimes r}$ preserves this inequality. We may then let $\varepsilon\downarrow0$, since
$\sigma^{\otimes r}\le K\overline{\sigma}_r$ implies that the
support of $\sigma^{\otimes r}$ is contained in that of
$\overline{\sigma}_r$. On the latter support,
$\log_2(K\overline{\sigma}_r)
=(\log_2 K)I+\log_2\overline{\sigma}_r$. Hence
\begin{align}
  D(\sigma^{\otimes r}\Vert\overline{\sigma}_r)
  &= \operatorname{Tr}\!\left[\sigma^{\otimes r}
     \bigl(\log_2\sigma^{\otimes r}
           -\log_2\overline{\sigma}_r\bigr)\right] \nonumber\\
  &\le \operatorname{Tr}\!\left[\sigma^{\otimes r}
     \bigl(\log_2(K\overline{\sigma}_r)
           -\log_2\overline{\sigma}_r\bigr)\right] \nonumber\\
  &= (\log_2 K)\operatorname{Tr}(\sigma^{\otimes r})
   = \log_2(r+1).\nonumber
\end{align}}
\begin{equation}
  D(\sigma^{\otimes r}\Vert\overline{\sigma}_r)
  \le \log_2 K=\log_2(r+1),
\end{equation}
which is the upper bound Eq.~\eqref{ERlog2}.~\hfill$\blacksquare$

The pinching estimate just proved gives
\begin{equation}
  E_R(\sigma^{\otimes r})
  \le E_R(\overline{\sigma}_r)+\log_2(r+1).
\end{equation}
It remains to bound $E_R(\overline{\sigma}_r)$. Recall that Alice's
input measurement yields outcome $m$ with probability $p_m$ and
leaves the joint input in the conditional state $\rho_m$. Let
$\sigma_m=\widehat{\mathcal N}^{\otimes r}(\rho_m)$ denote the
corresponding output, including the local memories. By
Eq.~\eqref{eq:app-pinching-commutes}, averaging over the input
measurement outcomes gives
$\overline{\sigma}_r=\sum_m p_m\sigma_m$. Convexity of the ordinary
REE therefore implies
\begin{equation}
  E_R(\overline{\sigma}_r)\le\sum_m p_m E_R(\sigma_m),
\end{equation}
where outcomes with $p_m=0$ are omitted.

On branch $m$, Alice and Bob can transform $\rho_m\otimes J_{r,m}$
into $\sigma_m$ by LOCC. Monotonicity under LOCC and subadditivity
therefore give
\begin{equation}
  E_R(\sigma_m)
  \le E_R(\rho_m\otimes J_{r,m})
  \le E_R(\rho_m)+E_R(J_{r,m}).
\end{equation}
Moreover, since Alice obtains the ensemble $\{p_m,\rho_m\}$ by a
local measurement on $\rho^{\otimes r}$, monotonicity on average gives
\begin{equation}
  \sum_m p_m E_R(\rho_m)\le E_R(\rho^{\otimes r}).
\end{equation}
Combining these inequalities with the pinching estimate yields
\begin{align}
  E_R(\sigma^{\otimes r})
  &\le E_R(\rho^{\otimes r})
       +\sum_{m=0}^{r} p_m E_R(J_{r,m}) \notag\\
  &\quad+\log_2(r+1).
  \label{eq:app-block-cost}
\end{align}

\paragraph*{Matching the sector weights.}
Recall the state $|\phi_x\rangle$ introduced in the main text, where
$x=\langle1|\rho_A|1\rangle$. This is 
\begin{equation}
  |\phi_x\rangle_{RA}
  =\sqrt{1-x}\,|0\rangle_R|0\rangle_A
   +\sqrt{x}\,|1\rangle_R|1\rangle_A ,
\end{equation}
where $R$ is a reference qubit. In $|\phi_x\rangle^{\otimes r}$, each
pair of identical strings $|z\rangle_{R^r}|z\rangle_{A^r}$ of
Hamming weight $m$ has amplitude $[(1-x)^{r-m}x^m]^{1/2}$. Summing the squared
amplitudes over the $\binom{r}{m}$ such strings gives the sector
probability $p_m=\binom{r}{m}(1-x)^{r-m}x^m$, matching the
excitation-number distribution of the actual input $\rho_A^{\otimes r}$.

Then, recall that $\omega_x=(\mathrm{id}_R\otimes\mathcal N)(\phi_x)$,
where $\phi_x=|\phi_x\rangle\langle\phi_x|$. Let $P_m^R$ project the $r$ reference qubits onto
the subspace of Hamming weight $m$. Since the reference and input
strings in $|\phi_x\rangle^{\otimes r}$ are identical, projecting
the reference onto weight $m$ gives
\begin{equation}
  (P_m^R\otimes I_{A^r})|\phi_x\rangle^{\otimes r}
  = \sqrt{p_m}\,|\Phi_m\rangle,
\end{equation}
where $|\Phi_m\rangle$ is the normalized maximally entangled state
on the weight-$m$ sector. This $p_m$ is exactly the probability of
the input measurement outcome $m$ in Eq.~\eqref{eq:app-block-cost}.

The reference measurement acts on $R^r$, while the channel acts on
$A^r$, so the two operations commute. Measuring the reference after
the channel therefore gives the unnormalized conditional output
\begin{align}
  &(P_m^R\otimes I_{B^r})\,\omega_x^{\otimes r}\,
    (P_m^R\otimes I_{B^r}) \notag\\
  &\quad = p_m\,(\mathrm{id}_{R^r}\otimes\mathcal N^{\otimes r})
    (|\Phi_m\rangle\langle\Phi_m|)
   = p_m J_{r,m}.
\end{align}
Thus Alice obtains the sector resource $J_{r,m}$ with probability
$p_m$. Since the measurement is local to Alice, monotonicity of
the ordinary REE on average gives\footnote{To see this directly, let $\mathcal M$ denote Alice's measurement
with its outcome recorded. Apply the same measurement to an arbitrary
separable comparison state $\eta$. The two resulting states are
\begin{align}
  \mathcal M(\omega_x^{\otimes r})
  &= \sum_m p_m |m\rangle\langle m|_M\otimes J_{r,m}, \nonumber\\
  \mathcal M(\eta)
  &= \sum_m q_m |m\rangle\langle m|_M\otimes\eta_m ,\nonumber
\end{align}
where $q_m$ is the probability of outcome $m$ for $\eta$. Each
conditional state $\eta_m$ remains separable because the measurement
acts only on Alice's side. Data processing and the orthogonality of
the classical outcome states then give
\begin{align}
  D(\omega_x^{\otimes r}\Vert\eta)
  &\ge D\bigl(\mathcal M(\omega_x^{\otimes r})
              \Vert\mathcal M(\eta)\bigr) \notag\\
  &= D(p\Vert q)+\sum_m p_m D(J_{r,m}\Vert\eta_m) \notag\\
  &\ge \sum_m p_m E_R(J_{r,m}).\notag
\end{align}
The last step uses $D(p\Vert q)\ge0$ and the separability of each
$\eta_m$. Taking the infimum over separable $\eta$ yields Eq.~\eqref{eq:app-matched}.}
\begin{equation}
  \sum_{m=0}^r p_m E_R(J_{r,m})
  \le E_R(\omega_x^{\otimes r}).
  \label{eq:app-matched}
\end{equation}

Substituting Eq.~\eqref{eq:app-matched} into
Eq.~\eqref{eq:app-block-cost} and dividing by $r$ yields
\begin{equation}
  \frac{E_R(\sigma^{\otimes r})-E_R(\rho^{\otimes r})}{r}
  \le \frac{E_R(\omega_x^{\otimes r})}{r}
     +\frac{\log_2(r+1)}{r}.
\end{equation}
As $r\to\infty$, the left-hand side converges to the gain
$\Delta_{\mathcal N}(\rho)$ defined in Eq.~\eqref{eq:app-gain},
and the logarithmic term vanishes. Hence every joint input
$\rho_{XAY}$ with $\langle1|\rho_A|1\rangle=x$ satisfies
\begin{equation}
  \Delta_{\mathcal N}(\rho)\le E_R^\infty(\omega_x).\label{DeltaNbound}  
\end{equation}

To attain this gain at the specified population $x$, Alice prepares
$\phi_x$ locally, keeps $R$ as her memory, and sends $A$ through
$\mathcal N$. Bob's initial memory may be taken to be trivial.
The initial entanglement across the two laboratories is then zero,
and the final state shared by Alice and Bob is $\omega_x$. This
input attains the upper bound, proving
\begin{equation}
  \sup_{\rho_{XAY}:\,\langle1|\rho_A|1\rangle=x}
  \Delta_{\mathcal N}(\rho)
  = E_R^\infty(\omega_x).
\end{equation}

Taking the supremum over $x$ gives a bound on the gain in every
round. The telescoping argument of Appendix~\ref{app:tools}
therefore yields
\begin{equation}
  Q_2(\mathcal N)\le \sup_{0\le x\le1} E_R^\infty(\omega_x),\label{Q2boundAPP}
\end{equation}
which is the first inequality in Eq.~\eqref{eq:general}. In more detail, this inequality is proven as follows (while the second inequality is a direct consequence of $E_R^\infty \le E_R$).

\noindent \textbf{Proof.~}Consider the generic round $i$ of an adaptive $n$-use protocol. Let $\rho_i$ and
$\sigma_i$ be the joint states immediately before and after the
transmission, respectively, and let
$x_i=\langle1|(\rho_i)_{A_i}|1\rangle$ be the excited-state
population of the input qubit. Applying the fixed-population bound of Eq.~\eqref{DeltaNbound} to $\rho_i$ gives
\begin{equation}
  \Delta_{\mathcal N}(\rho_i)
  \le E_R^\infty(\omega_{x_i})
  \le G,~~G:=\sup_{0\le x\le1}E_R^\infty(\omega_x).
\end{equation}
Recall that $\Delta_{\mathcal N}(\rho_i)$ is the difference between the
output and input entanglement across the laboratory cuts, as specified
in Eq.~\eqref{eq:app-gain}.

Appendix~\ref{app:tools} shows how these gains add over the protocol.
The initial state is separable, and the LOCC between successive
transmissions satisfies
$E_R^\infty(\rho_{i+1})\le E_R^\infty(\sigma_i)$. Thus, for the
unconditional retained state $\zeta_n$, the telescoping estimate
underlying Eq.~\eqref{nGbound} gives
\begin{align}
  E_R^\infty(\zeta_n)
  &\le \sum_{i=1}^n \Delta_{\mathcal N}(\rho_i)
  \le \sum_{i=1}^n E_R^\infty(\omega_{x_i})
   \le nG .
\end{align}
If the protocol's target has Schmidt rank $M_n$ and its acceptance
probability is $a_n$, the retained-state test of
Appendix~\ref{app:tools} then yields
\begin{equation}
  a_n\frac{\log_2 M_n}{n}-\frac{h_2(a_n)}{n}
  \le \frac{E_R^\infty(\zeta_n)}{n}\le G .
\end{equation}
For any achievable rate, $a_n\to1$ as $n\to\infty$, so
$\limsup_{n\to\infty}(\log_2 M_n)/n\le G$. Taking the supremum
over achievable rates gives Eq.~\eqref{Q2boundAPP}.\hfill $\blacksquare$

\section{Comparison with the product-comparator hierarchy}
\label{app:hierarchy}

\subsection{A lower bound on every level}

To compare our converse with an entire hierarchy, we need a
lower bound on the value returned by every level. Such a bound,
combined with a smaller feasible upper bound on $Q_2$, proves
strict separation without evaluating the higher levels.

We use unnormalized Choi operators in this appendix:
\begin{equation}
  J_{\mathcal M}
  =(\mathrm{id}\otimes\mathcal M)(|I\rangle\langle I|),
  ~~ |I\rangle=|00\rangle+|11\rangle.
\end{equation}
The comparator set $\Theta$ of Refs.~\cite{b5,b7} consists of
completely positive maps $\mathcal M$ for which a Hermitian
operator $Y$ satisfies
\begin{equation}
  Y\ge \pm J_{\mathcal M}^{T_B},
  ~~ \operatorname{Tr}_B Y\le I.
\end{equation}
Here $T_B$ denotes partial transposition on the output qubit,
and both signs are required.

For the probe $\phi_x$ defined in the main text, introduce
$L_x=\operatorname{diag}(\sqrt{1-x},\sqrt{x})$. The corresponding
comparator output is
\begin{equation}
  \tau_x
  =(\mathrm{id}\otimes\mathcal M)(\phi_x)
  =(L_x\otimes I)J_{\mathcal M}(L_x\otimes I).
\end{equation}
Filtering $Y$ in the same way gives an operator $Y_x$ satisfying
\begin{equation}
  Y_x\ge\pm\tau_x^{T_B},
  ~~ \operatorname{Tr}Y_x\le
  \operatorname{Tr}L_x^2=1.
\end{equation}
Taking traces on the positive and negative spectral subspaces
of $\tau_x^{T_B}$ therefore gives
$\|\tau_x^{T_B}\|_1\le1$. Thus $\tau_x$ is feasible for the
state Rains relative entropy~\cite{b16},
\begin{equation}
  R(\omega)
  =\inf_{\substack{\tau\ge0\\
                  \|\tau^{T_B}\|_1\le1}}
       D(\omega\Vert\tau).
\end{equation}
For possibly subnormalized comparators, $D$ is defined by the
same trace formula as in Appendix~\ref{app:tools}.

The hierarchy in Ref.~\cite[Prop.~6.1]{b7} compares
$\mathcal N^{\otimes k}$ with a product comparator
$\mathcal M^{\otimes k}$, selected through a single-copy
optimization. The following argument holds for every
$\mathcal M\in\Theta$, independently of this selection.
Testing the channel divergence on $\phi_x^{\otimes k}$,
using $D^\#_\alpha\ge D$ for $1<\alpha\le2$
\cite[Prop.~2.1]{b7}, and using additivity of $D$ on product
pairs gives
\begin{align}
  \frac1k D^\#_\alpha
  (\mathcal N^{\otimes k}\Vert\mathcal M^{\otimes k})
  &\ge \frac1k D
  (\omega_x^{\otimes k}\Vert\tau_x^{\otimes k})
  \nonumber\\
  &=D(\omega_x\Vert\tau_x)
  \ge R(\omega_x).
  \label{eq:fst-floor}
\end{align}

For two-qubit states, the Rains relative entropy equals the
PPT-relative entropy~\cite[Theorem~11]{b9}, and PPT is equivalent
to separability~\cite{b14,b15}. Hence
$R(\omega_x)=E_R(\omega_x)$. Taking the supremum over $x$ in
Eq.~\eqref{eq:fst-floor} shows that the single-copy state bound
$\sup_x E_R(\omega_x)$ in Eq.~\eqref{eq:general} is no larger
than any level of this product-comparator hierarchy.
The argument uses the product form of the comparator,
without assuming additivity of the Rains relative entropy.

\subsection{A computable witness for strict separation}

A feasible separable comparison state gives an upper estimate
on $E_R$. To obtain the lower estimate required in
Eq.~\eqref{eq:fst-floor}, choose a strictly positive state $S$
and define
\begin{equation}
  K=(D\ln)_S[\omega_x],
\end{equation}
where $(D\ln)_S$ is the Fr\'echet derivative of the natural
matrix logarithm at $S$. The state $S$ need not be separable.

Convexity of relative entropy in its second argument gives
\begin{equation}
  D(\omega_x\Vert\tau)
  \ge D(\omega_x\Vert S)
     +\frac{1-\operatorname{Tr}(K\tau)}{\ln2},
\end{equation}
where $\operatorname{Tr}(KS)=\operatorname{Tr}\omega_x=1$.
For every Rains-feasible $\tau$, trace-norm duality implies
\begin{align}
  \operatorname{Tr}(K\tau)
  &=\operatorname{Tr}(K^{T_B}\tau^{T_B}) \nonumber\\
  &\le \|K^{T_B}\|_\infty
        \|\tau^{T_B}\|_1
  \le \|K^{T_B}\|_\infty.
\end{align}
Consequently,
\begin{equation}
  R(\omega_x)
  \ge D(\omega_x\Vert S)
     +\frac{1-\|K^{T_B}\|_\infty}{\ln2}.
  \label{eq:log-witness}
\end{equation}
This expression supplies the hierarchy floors plotted in
Fig.~\ref{fig:1}.

For numerical evaluation, let $s_i$ be the eigenvalues of $S$
and express $\omega_x$ in the same eigenbasis. Then
\begin{equation}
  K_{ij}=(\omega_x)_{ij}
  \begin{cases}
    \displaystyle
    \frac{\ln s_i-\ln s_j}{s_i-s_j},
       &s_i\ne s_j,\\[6pt]
    \displaystyle\frac1{s_i},
       &s_i=s_j.
  \end{cases}
\end{equation}
Only $S$ must be strictly positive; $\omega_x$ may be
rank deficient.

As an explicit certificate, take $(g,p)=(0.5,0.15)$ and
$x=0.374$. In the basis $00,01,10,11$, choose
\begin{equation}
  S=
  \begin{pmatrix}
    A&0&0&C\\
    0&B&0&0\\
    0&0&D_0&0\\
    C&0&0&1-A-B-D_0
  \end{pmatrix},
\end{equation}
with
\begin{align*}
  A&=0.57191440, & B&=0.04430781,\\
  D_0&=0.23130781, & C&=0.10123607.
\end{align*}
Evaluation with outward rounding gives
\begin{equation}
  R(\omega_x)>0.15689558.
\end{equation}
For comparison, the feasible split $\delta=0.72$ and
$t=25/36$, with $q$ fixed by Eq.~\eqref{2conds},
gives
\begin{align}
  Q_2(\mathcal F_{0.5,0.15})
  &\le t\max_x f_\delta(x)
     +(1-t)\max_x j_{1-2q}(x) \notag \\
  &<0.153401.
\end{align}
Even this separate maximization lies below the hierarchy
floor. Retaining the common population and optimizing the
split further strengthens the separation. The floor bounds
the value of the converse, rather than an achievable
communication rate.

\section{Extension to simultaneous excitation and relaxation}
\label{app:thermal}

The main text defines the thermal channel
$\mathcal F_{\gamma,p,N}$ and its parameters in
Eqs.~\eqref{eq:thermal-channel} and \eqref{eq:thermal-parameters}.
Here we evaluate the state bound of Eq.~\eqref{eq:general} using
the probe output $\omega_x$ in Eq.~\eqref{eq:thermal-probe}.
The calculation applies to any physical phase-covariant parameters
$(u,d,c)$, including those outside the thermal parametrization.

\paragraph*{Reduction of the separable comparison states.}
The state $\omega_x$ is invariant under the opposite phase rotations
$V_\phi=U_\phi^*\otimes U_\phi$ on the reference and output.
Consequently, the twirling map
\begin{equation}
  \mathcal T(\xi)
  =\int_0^{2\pi}\frac{d\phi}{2\pi}\,
    V_\phi\xi V_\phi^\dagger
\end{equation}
preserves separability, fixes $\omega_x$, and satisfies
\begin{equation}
  D(\omega_x\Vert\mathcal T(\xi))
  \le D(\omega_x\Vert\xi)
\end{equation}
by data processing. This average preserves the diagonal entries
and the coherence between $|00\rangle$ and $|11\rangle$.
We may also take the comparison state to be real. Indeed,
$\omega_x^*=\omega_x$ implies
$D(\omega_x\Vert\xi^*)=D(\omega_x\Vert\xi)$, while convexity gives
\begin{equation}
  D\!\left(\omega_x\middle\Vert\frac{\xi+\xi^*}{2}\right)
  \le D(\omega_x\Vert\xi).
\end{equation}
Complex conjugation and averaging preserve separability.

It therefore suffices to consider comparison states
\begin{equation}
  \xi=
  \begin{pmatrix}
    A&0&0&C\\
    0&B&0&0\\
    0&0&D&0\\
    C&0&0&E
  \end{pmatrix},
  \label{eq:app-comparator}
\end{equation}
where $C$ is real. Normalization, positivity, and separability are
equivalent to
\begin{align}
  &A,B,D,E\ge0,~~ A+B+D+E=1,\notag\\
  &C^2\le AE,~~ C^2\le BD .
  \label{eq:app-comparator-constraints}
\end{align}
The first quadratic inequality ensures positivity of the
$|00\rangle,|11\rangle$ block. Partial transposition moves $C$
into the block with diagonal entries $B,D$, giving the second
inequality. For two qubits, positivity under partial transpose
is necessary and sufficient for separability~\cite{b14,b15}.

\paragraph*{Explicit relative-entropy calculation.}
Let $a_x,b_x,d_x,e_x$ denote the diagonal entries of $\omega_x$
in the basis order of Eq.~\eqref{eq:thermal-probe}, and write
$v_x=c\sqrt{x(1-x)}$. Introduce the two-dimensional blocks
\begin{equation}
  \Omega_x=
  \begin{pmatrix}a_x&v_x\\v_x&e_x\end{pmatrix},
  ~~
  \Xi=\begin{pmatrix}A&C\\C&E\end{pmatrix}.
\end{equation}
The eigenvalues of $\omega_x$ are $b_x,d_x,\lambda_+,\lambda_-$,
where
\begin{equation}
  \lambda_\pm=
  \frac{a_x+e_x\pm\sqrt{(a_x-e_x)^2+4v_x^2}}{2}.
\end{equation}
Its von Neumann entropy in bits is therefore
\begin{equation}
  S(\omega_x)
  =-b_x\log_2 b_x-d_x\log_2 d_x
   -\sum_{\nu=\pm}\lambda_\nu\log_2\lambda_\nu .
\end{equation}
Using the same block decomposition for $\xi$ gives
\begin{align}
  D(\omega_x\Vert\xi)
  &=-S(\omega_x)-b_x\log_2 B-d_x\log_2 D\notag\\
  &\quad-\operatorname{Tr}(\Omega_x\log_2\Xi).
  \label{eq:app-thermal-relative-entropy}
\end{align}
Thus evaluation requires scalar logarithms and the logarithm of
a single $2\times2$ matrix. We use $0\log_2 0=0$ and the usual
support convention: the relative entropy is infinite unless
$\operatorname{supp}\omega_x\subseteq\operatorname{supp}\xi$.

Let $\mathcal C$ denote the comparison states satisfying
Eq.~\eqref{eq:app-comparator-constraints}. The symmetry reduction
above gives the exact optimization
\begin{equation}
  E_R(\omega_x)=\min_{\xi\in\mathcal C}D(\omega_x\Vert\xi).
\end{equation}
Moreover, any feasible choice $\xi_x\in\mathcal C$ for each
population gives
\begin{equation}
  Q_2(\mathcal F_{\gamma,p,N})
  \le\sup_{0\le x\le1}E_R(\omega_x)
  \le\sup_{0\le x\le1}D(\omega_x\Vert\xi_x).
\end{equation}
The numerical procedure in Appendix~\ref{app:numerics} constructs
such comparison states and bounds the continuous supremum over
$x$, producing the solid curves in Fig.~\ref{fig:2}.

\paragraph*{Entanglement-breaking boundary.}
Partial transposition of $\omega_x$ gives the condition
$v_x^2\le b_xd_x$, or
\begin{equation}
  x(1-x)c^2\le x(1-x)ud.
\end{equation}
At $x=1/2$, $\omega_x$ is the normalized Choi state. Its
separability therefore characterizes entanglement breaking, giving
the exact condition $c^2\le ud$. In this region $Q_2=0$, and the
probe outputs are separable for every $x$. 
Substituting $u=\gamma N$, $d=\gamma(1-N)$, and
$c=(1-2p)\sqrt{1-\gamma}$, the entanglement-breaking
condition becomes
\begin{equation}
  (1-2p)^2(1-\gamma)\le \gamma^2 N(1-N).
\end{equation}

\section{Numerical evaluation of the bounds}
\label{app:numerics}

\subsection{The shared-population upper bound for the dephasing-damping channel}

The main text derives the mixture bound
Eq.~\eqref{eq:shared}. Here we specify its feasible search
interval and how to bound the continuous maximization over
$x$.

For $0<g<1$ and $0<p<1/2$, the matching conditions determine
the branch parameters from $t$:
\begin{align}
  \delta(t)&=\frac gt,  \label{eq:app-split}\\
  s(t)&=1-2q(t)
       =\frac{c-\sqrt{t(t-g)}}{1-t},
  ~~ c=(1-2p)\sqrt{1-g}. \nonumber
\end{align}
The conditions $\delta\le1$ and $0\le s\le1$ give
$t_{\mathrm{lo}}\le t\le t_{\mathrm{hi}}$, where
\begin{align}
  t_{\mathrm{hi}}
  &=\frac{g+\sqrt{g^2+4c^2}}2, \nonumber\\
  t_{\mathrm{lo}}
  &=
  \begin{cases}
    g,&c\le1-g,\\[2pt]
    \displaystyle
    \frac{(1-c)^2}{2(1-c)-g},&c>1-g.
  \end{cases}
  \label{eq:app-t-range}
\end{align}
At $t_{\mathrm{hi}}$, the residual branch is completely
dephasing, so $s=0$.

Allowing negative $s$ cannot improve the bound. Such feasible
weights satisfy $t>t_{\mathrm{hi}}$. Since $j_s(x)\ge0$ and
$f_\delta(x)$ is nonnegative and nonincreasing in $\delta$,
\begin{align}
  t f_{g/t}(x)+(1-t)j_{s(t)}(x)
  &\ge t f_{g/t}(x) \nonumber\\
  &\ge t_{\mathrm{hi}}f_{g/t_{\mathrm{hi}}}(x).
\end{align}
The last expression is exactly the shared-population
objective at $t_{\mathrm{hi}}$. Thus the interval in
Eq.~\eqref{eq:app-t-range} suffices.

For a fixed feasible weight, write
\begin{equation}
  F_t(x):=U_x\bigl(t,\delta(t),q(t)\bigr).
\end{equation}
Both branch functions are concave in $x$, so $F_t$ is
concave. A tangent at any $x_0\in(0,1)$ therefore gives
\begin{align}
  \max_{0\le x\le1}F_t(x)
  \le F_t(x_0)
  +\max\bigl\{
     &-x_0F_t'(x_0), \nonumber\\
     &(1-x_0)F_t'(x_0)
     \bigr\}.
  \label{eq:app-tangent}
\end{align}
A feasible $t$ and an upper estimate of this tangent bound
already certify an upper bound on $Q_2$. Locating the
optimal weight is needed only to tighten the result.
Boundary channels are evaluated using the exact values
or damping converse specified in the main text.

\subsection{Earlier converses and the achievable comparison}

The earlier upper envelope in Fig.~\ref{fig:1} is the
smallest of the evaluated upper bounds: half the channel
mutual information, the entanglement-of-formation bound
of Ref.~\cite{b10}, the geometric $\Theta$ bound
\cite{b5}, feasible two-copy sharp R\'enyi estimates
\cite{b7}, and component-based bounds.

For the latter, the balanced-squashing bound on amplitude
damping is~\cite{b3}
\begin{equation}
  B_{\mathrm{bal}}(g)
  =\max_{0\le x\le1}
   \left[
     h_2((1-g/2)x)-h_2(gx/2)
   \right].
\end{equation}
Serial composition gives the upper bound
$\min\{B_{\mathrm{bal}}(g),1-h_2(p)\}$.
The split at $t=t_{\mathrm{hi}}$ has a completely dephasing
branch, so convexity of channel squashed entanglement
also gives~\cite{b17}
\begin{equation}
  Q_2(\mathcal F_{g,p})
  \le t_{\mathrm{hi}}\,
      B_{\mathrm{bal}}(g/t_{\mathrm{hi}}).
\end{equation}
This component-mixture estimate is included in the
earlier evaluated envelope.

The dashed achievable curve in Fig.~\ref{fig:0} is the
two-rail rate~\cite{b4,b8},
\begin{equation}
  R_{\mathrm{2rail}}(g,p)
  =\frac{1-g}{2}
    \left[1-h_2\bigl(2p(1-p)\bigr)\right].
\end{equation}

\subsection{Evaluation of the geometric $\Theta$ bound}

Using the unnormalized Choi convention of
Appendix~\ref{app:hierarchy}, let $J$ and $M$ denote the
Choi operators of the physical channel and a comparator
in $\Theta$. The geometric channel divergence is
\cite{b5}
\begin{align}
  \widehat D_\alpha(\mathcal N\Vert\mathcal M)
  &=\frac{1}{\alpha-1}
    \log_2\left\|
      \operatorname{Tr}_B G_\alpha(M,J)
    \right\|_\infty, \nonumber\\
  G_\alpha(M,J)
  &=M^{1/2}
    (M^{-1/2}JM^{-1/2})^\alpha
    M^{1/2},
\end{align}
with the support convention of Ref.~\cite{b5}.
The plotted values use $\alpha=1+2^{-20}$, as in
Ref.~\cite{b4}.

Phase covariance permits averaging $M$ under
$U_\phi^*\otimes U_\phi$ without increasing the objective.
The witness $Y$ is averaged under
$U_\phi^*\otimes U_\phi^*$, as required by partial
transposition. Averaging also with the complex conjugate
allows a real comparator
\begin{equation}
  M=
  \begin{pmatrix}
    a&0&0&z\\
    0&b&0&0\\
    0&0&v&0\\
    z&0&0&e
  \end{pmatrix}.
\end{equation}

Let $r_2,r_3$ be the middle diagonal entries of the
averaged witness. Its constraints imply
$b\le r_2\le1-a$ and $v\le r_3\le1-e$.
Positivity of the middle blocks of $Y\pm M^{T_B}$ gives
\begin{align}
  2|z|
  &\le\sqrt{(r_2+b)(r_3+v)}
      +\sqrt{(r_2-b)(r_3-v)}
      \nonumber\\
  &\le2\sqrt{r_2r_3}
   \le2\sqrt{(1-a)(1-e)}.
\end{align}
Replacing $b,v$ by $1-a,1-e$ therefore produces a larger
Choi operator that is trace preserving and PPT, and hence
remains feasible in $\Theta$. For $1<\alpha\le2$, increasing
the comparator cannot increase the geometric divergence.
The minimization can consequently be restricted to
\begin{equation}
  M=
  \begin{pmatrix}
    a&0&0&z\\
    0&1-a&0&0\\
    0&0&1-e&0\\
    z&0&0&e
  \end{pmatrix},
  ~~
  \begin{gathered}
    0\le a,e\le1,\\
    z^2\le\min\{ae,(1-a)(1-e)\}.
  \end{gathered}
\end{equation}
Only one two-dimensional block and two scalar entries
are needed for the matrix powers. Exact capacities are
used at the pure-dephasing and entanglement-breaking
endpoints.

\subsection{Numerical evaluation of the thermal state-REE bound}

We evaluate the thermal upper bound in
Eq.~\eqref{gendephdamp} by constructing a separable comparison
state $\xi_x$ for every population $x$ and bounding the
resulting relative entropy uniformly over $[0,1]$.
This procedure gives the solid curves in Fig.~\ref{fig:2}.

Choose a strictly positive two-qubit PPT state $S$ at a
reference population $x_0\in(0,1)$, using the parametrization
in Appendix~\ref{app:thermal}. Define
\begin{equation}
  V_x=\operatorname{diag}\left(
    \sqrt{\frac{1-x}{1-x_0}},
    \sqrt{\frac{x}{x_0}}
  \right)\otimes I,
  ~~ S'_x=V_xSV_x.
\end{equation}
The probe outputs satisfy
$\omega_x=V_x\omega_{x_0}V_x$.
Since local filtering preserves separability, the state
\begin{equation}
  \xi_x=\frac{S'_x}{\operatorname{Tr}S'_x}
\end{equation}
is a feasible comparator in Eq.~\eqref{gendephdamp}.
Therefore, defining
\begin{align}
  F(x)&=D(\omega_x\Vert\xi_x) \nonumber\\
      &=D(\omega_x\Vert S'_x)
        +\log_2\operatorname{Tr}S'_x,
  \label{eq:app-filtered-majorant}
\end{align}
we obtain
\begin{equation}
  Q_2(\mathcal F_{\gamma,p,N})
  \le \sup_{0\le x\le1}E_R(\omega_x)
  \le \max_{0\le x\le1}F(x).
\end{equation}
The maximum exists because $F$ is continuous on $[0,1]$,
with endpoint values defined by continuity.

The function $F$ is also concave. For
$x=\sum_i p_i x_i\in(0,1)$, the local instrument
$A_i=\sqrt{p_i}\,V_{x_i}V_x^{-1}$ satisfies
$\sum_i A_i^\dagger A_i=I$ and maps
$(\omega_x,S'_x)$ to the flagged pairs
$(p_i\omega_{x_i},p_iS'_{x_i})$.
Data processing thus gives
\begin{equation}
  D(\omega_x\Vert S'_x)
  \ge\sum_i p_iD(\omega_{x_i}\Vert S'_{x_i}).
\end{equation}
The normalization term is concave as well, because
$\operatorname{Tr}S'_x$ is positive and affine in $x$.

Concavity allows us to certify the continuous maximum.
For $0<h<\min\{x_0,1-x_0\}$, set
\begin{equation}
  s_-=\frac{F(x_0)-F(x_0-h)}h,
  ~~
  s_+=\frac{F(x_0+h)-F(x_0)}h.
\end{equation}
These secant slopes give
\begin{equation}
  \max_{0\le x\le1}F(x)
  \le F(x_0)+
  \max\{0,-x_0s_+,(1-x_0)s_-\}.
  \label{eq:app-secant-bound}
\end{equation}
A feasible $S$ and an outward-rounded evaluation of this
expression certify a thermal upper bound. Optimizing $S$
improves its tightness but is unnecessary for validity.


\begin{thebibliography}{99}
\bibitem{ED0}For mechanical device A, the quoted $T_1$ and $T_2$ were
measured at bias voltages of approximately $40\,\mathrm{V}$
and $50\,\mathrm{V}$, respectively. This curve therefore
represents an illustrative combination of reported parameters.
\bibitem{ED1} It is easy to show that this is an equivalent representation. On $x=\rho_{11}$ and
$z=\rho_{01}$, amplitude damping with decay
probability $g$ and dephasing with phase-flip probability $p$ act as $\mathcal A_g:\quad (x,z)
  \longmapsto \bigl((1-g)x,\sqrt{1-g}\,z\bigr)$ and 
  $\mathcal D_p:\quad (x,z)
  \longmapsto \bigl(x,(1-2p)z\bigr)$.
Their composition $\mathcal D_p\circ\mathcal A_g$ therefore acts as $(x,z)\longmapsto\bigl((1-g)x,cz\bigr)$ with $c=(1-2p)\sqrt{1-g}$.
Now consider the convex mixture
$t\mathcal A_\delta+(1-t)\mathcal D_q$. Its output population and
coherence are the weighted averages of the two branch outputs:
\begin{align}
  x' &= t(1-\delta)x+(1-t)x=(1-t\delta)x,\notag\\
  z' &= \bigl[t\sqrt{1-\delta}+(1-t)(1-2q)\bigr]z .\notag
\end{align}
Thus the mixture agrees with $\mathcal D_p\circ\mathcal A_g$ on
every input if and only if Eq.~\eqref{2conds} holds.
\bibitem{ED2}In fact, for the dephasing branch $\mathcal D_q$, the probe
output is supported on $\{|00\rangle,|11\rangle\}$ and has matrix
\begin{equation}
  \omega_x^{\mathcal D_q}
  =\begin{pmatrix}
    1-x & s\sqrt{x(1-x)}\\
    s\sqrt{x(1-x)} & x
  \end{pmatrix}.\notag
\end{equation}
Its eigenvalues are $\ell_s(x)$ and $1-\ell_s(x)$.
Thus its entropy is $h_2(\ell_s(x))$, while each marginal has
entropy $h_2(x)$. The hashing inequality~\cite{b8} gives an
achievable entanglement distillation rate
$j_s(x)=h_2(x)-h_2(\ell_s(x))$, and therefore
$j_s(x)\le E_R^\infty(\omega_x^{\mathcal D_q})$.
For the upper bound, the separable state
$\xi_x=(1-x)|00\rangle\langle00|+x|11\rangle\langle11|$ gives $E_R^\infty(\omega_x^{\mathcal D_q})\le E_R(\omega_x^{\mathcal D_q})\le D(\omega_x^{\mathcal D_q}\Vert\xi_x)=h_2(x)-h_2(\ell_s(x))=j_s(x)$.
\bibitem{ED3}
The probe $\phi_x$ is prepared entirely on Alice's side,
so its initial entanglement between the laboratories is zero.
Applying the mixture-gain inequality of
Ref.~\cite[Lemma~10]{b1} to this common input gives $
E_R^\infty(\omega_x^{\mathcal F_{g,p}})
 \le t E_R^\infty(\omega_x^{\mathcal A_\delta})
 +(1-t)E_R^\infty(\omega_x^{\mathcal D_q})$.
\bibitem{ED4}
Indeed, defining
$\mathcal X(\rho)=\sigma_x\rho\sigma_x$, the generalized
dephasing-damping channel satisfies
\begin{equation}
  \mathcal F_{\gamma,p,N}
  =(1-N)\mathcal F_{\gamma,p,0}
  +N\,\mathcal X\circ\mathcal F_{\gamma,p,0}\circ\mathcal X .\notag
\end{equation}
One thermal channel use can therefore be simulated using
one zero-temperature channel use and a shared random bit:
with probability $N$, apply a bit flip before and after
storage, and otherwise apply neither. Discarding the
random bit gives the thermal channel. Since these
operations are available under two-way classical
assistance,
\begin{equation}
  Q_2(\mathcal F_{\gamma,p,N})
  \le Q_2(\mathcal F_{\gamma,p,0})
  \le U(\gamma,p).\notag
\end{equation}
Thus the plotted zero-temperature ceilings also constrain
thermal qubit memories with the same $T_1$ and $T_2$.
\end{thebibliography}
\end{document}